\documentclass[openacc]{rstransa_arxiv}

\usepackage{graphicx}
\usepackage{epstopdf, epsfig}
\usepackage{amsmath,amssymb,amsfonts}
\usepackage{xcolor, soul}
\usepackage{bm}
\usepackage[labelfont=bf]{caption}
\usepackage{hyperref}
\usepackage{lineno}
\usepackage{booktabs}
\usepackage{array}
\usepackage{multirow}
\usepackage{caption}
\usepackage{subcaption}
\usepackage{bigdelim}
\usepackage{indentfirst}  
\graphicspath{{./figures/}}

\newcommand{\dee}{\mathrm{d}}

\newcommand{\dd}{\partial}
\newcommand{\avg}[1]{\langle #1 \rangle}

\definecolor{darkgreen}{RGB}{0,175,0}

\jname{rsta}
\Journal{Proceedings A R. Soc}

\begin{document}

\title{Intermittency and spontaneous stochasticity in a minimal dynamical model of the turbulent cascade}

\author{
  Giovanni Francesco Zirilli$^{1,2}$, Piyush Garg$^{3,\dagger}$, Bruno Magacho$^{4}$, Pietro Dragoni$^{5}$, Matthieu Chatelain$^{6}$, and J\'er\'emie Bec$^{2}$}

\address{
	$^{1}$Scuola Normale Superiore, University of Pisa, Italy\\
	$^{2}$Universit\'e C\^ote d'Azur, CNRS, Institut de Physique de Nice, France\\
	$^{3}$ Complex Fluids and Flows Unit, Okinawa Institute of Science and Technology Graduate University, Japan\\
  	$^{4}$Instituto de Matemática Pura e Aplicada, IMPA, Rio de Janeiro, Brazil\\
	$^{5}$Université Paris-Saclay, CEA, CNRS, Institut de physique théorique, Gif-sur-Yvette, France\\
	$^{6}$Univ Lyon, Ens de Lyon, Univ Claude Bernard, CNRS, Laboratoire de Physique, Lyon, France}

\subject{xxxxx, xxxxx, xxxx}


\corres{Giovanni Francesco Zirilli\\
  \email{giovanni.zirilli@sns.it}\\[\baselineskip]
  $^\dagger$Deceased October 24, 2025.}

\begin{abstract}
A stochastic cascade model on a dyadic tree is introduced to replicate the statistical features of energy in turbulent flows. Energies of the coarse grained modes are taken to evolve through a Markov jump process with self-similar/state-dependent rates. Scale fluxes are modeled by scale-local, bidirectional, and conservative transfers while permutations of the lattice replicate advective phenomena.  Under steady forcing and small-scale dissipation, the model reaches a non-equilibrium stationary state described by an exact flux balance, an analog of Kolmogorov's four-fifths law with finite-size corrections. Higher-order energy moments show anomalous scaling, controlled by the transfer fraction, the stationary statistics are consistent with a log-divisible multiplicative structure. Finally, small-scale perturbations have been found to propagate upscale in finite time and produce order-one separations also in the infinite-depth limit. This, analogous to spontaneous stochasticity, is robust to the perturbation protocol. The model thus offers a tractable setting where intermittency and loss of predictability emerge from the same cascade dynamics.

\end{abstract}




\maketitle

\begin{center}
\begin{minipage}{0.75\linewidth}
\itshape
Our friend and colleague Piyush Garg passed away unexpectedly before we could complete this work together. We remember with warmth the ideas, conversations, and enthusiasm he shared with us, and dedicate this article to his memory.
\end{minipage}
\end{center}


\section{Introduction}
\label{sec:intro}

Fluid turbulence is a paradigmatic non-equilibrium phenomenon in which energy injected at large scales cascades through a hierarchy of interacting eddies before being dissipated at small scales. Despite more than a century of research, a complete statistical-physics description of this cascade remains elusive. Three closely related phenomena lie at the heart of the challenge. The first is \textit{anomalous dissipation}: the persistence of a finite mean dissipation rate in the limit of vanishing viscosity. The second is \textit{intermittency}: the breakdown of self-similarity and the emergence of intense, spatially and temporally localised fluctuations. The third is \textit{spontaneous stochasticity}: the loss of uniqueness in the inviscid limit, whereby infinitesimal perturbations propagate to finite scales and render the dynamics intrinsically unpredictable. Understanding how these phenomena emerge from cascade dynamics, and whether they are different manifestations of a common underlying mechanism, remains a central open problem.

Models of turbulent cascades can be organised by increasing levels of complexity and the range of physical phenomena they aim to capture. At the most elementary level, Richardson's picture of a hierarchy of eddies successively breaking down into smaller ones provides a qualitative description of energy transfer across scales~\cite{richardson1922weather}. Kolmogorov's 1941 (K41) theory placed this phenomenology on a quantitative footing~\cite{kolmogorov1941local}: assuming a constant mean energy flux across scales, K41 predicts self-similar inertial-range statistics. In particular, the exact four-fifths law establishes a scale-independent mean energy flux and forms the cornerstone of the \textit{Richardson--Kolmogorov cascade} paradigm.

Deviations from the self-similar, mean-field picture of K41 soon became apparent. Landau argued that fluctuations in the dissipation rate should affect inertial-range statistics~\cite{landau1944problem}, while measurements by Batchelor and Townsend revealed increasingly strong fluctuations at small scales \cite{batchelor1949nature}. These observations motivated the refined similarity hypotheses proposed independently by Kolmogorov and Obukhov in 1962~\cite{kolmogorov1962refinement,obukhov1962some}, in which the local energy flux is treated as a fluctuating quantity whose randomness persists throughout the cascade. This viewpoint leads naturally to \textit{multiplicative cascade} descriptions, where scale-to-scale energy transfer is represented by independent, identically distributed (i.i.d.) random multipliers~\cite{mandelbrot1974intermittent,frisch1978simple}.  Such models reproduce anomalous scaling and intermittency~\cite{monin1971statistical,frisch1995turbulence,dubrulle2019beyond,benzi2022multifractal} and connect closely to the theory of log-infinitely divisible processes and multiplicative chaos~\cite{kahane1985chaos,dubrulle1998towards,bacry2003log,rhodes2014gaussian}. However, they remain inherently kinematic: they specify instantaneous statistics of energy transfer without describing the explicit temporal dynamics that generate them.

This limitation has motivated the development of \textit{dynamical cascade} models, in which energy transfers evolve explicitly in time via stochastic or deterministic rules. The best-known examples are shell models, which replace the continuum of Fourier modes with logarithmically spaced shells coupled through nonlinear interactions that preserve key conservation laws~\cite{biferale2003shell,ditlevsen2010turbulence}. By providing explicit dynamical rules for scale-to-scale energy exchanges, shell models bridge the gap between phenomenological cascade theories and fully resolved simulations. They have become a natural framework for studying singular behaviour in the inviscid limit~\cite{dombre1998intermittency}, anomalous dissipation~\cite{mattingly2007simple,barbato2011anomalous}, the emergence of intermittency~\cite{jensen1991intermittency,benzi2003intermittency,mailybaev2022shell}, and spontaneous stochasticity~\cite{crisanti1993intermittency,mailybaev2016spontaneous,bandak2024spontaneous,froge2025analog,mailybaev2026renormalization}. Despite these undeniable successes, a problematic step in constructing shell models is the truncation of quadratic interactions to a discrete set of Fourier variables. Recent formulations have attempted to circumvent this limitation by introducing random, non-local interactions via network couplings between scales~\cite{gurcan2021dynamical} or by considering hierarchical multi-branch models~\cite{aurell1994hierarchical,benzi1997one,tuteri2026multi}. Here we pursue a different strategy based on the locality of space-scale transfers in physical space. We construct a continuous-time Markov jump process on a dyadic tree whose transition rates derive directly from the Kármán--Howarth--Monin--Hill (KHMH) equation~\cite{hill2001equations,hill2002exact}, which governs the conservation of velocity-increment energy across space and scale.

The dynamical cascade formulated here shares structural features with several well-known models in statistical physics, including the asymmetric simple exclusion process (ASEP)~\cite{derrida1998exactly,golinelli2006asymmetric}, zero-range processes \cite{evans2005nonequilibrium}, and lattice-gas transport models \cite{spohn1991large,kipnis1998scaling}.
These similarities suggest that tools developed for these systems, particularly macroscopic fluctuation theory (MFT) \cite{bertini2015macroscopic,derrida2007non}, may provide a framework for studying steady-state fluctuations in the model here proposed. 
These analogies highlight conceptual links between turbulence and non-equilibrium statistical physics. 
On the one hand turbulence can be viewed as a \textit{flux-driven system}: energy is injected, transported across scales, and dissipated in a statistically stationary yet irreversible regime. 
For example, the  irreversibility of energy transfers at the trajectory level can be characterised in terms of entropy production and  fluctuation theorems \cite{gallavotti1995dynamical,jarzynski1997nonequilibrium}.
More important for our work,  turbulence research has highlighted spontaneous stochasticity, whereby the dynamics remain stochastic even in the joint limit of vanishing viscosity and vanishing noise amplitude \cite{bernard1998slow,eyink2011stochastic}.
This intrinsic unpredictability is intimately linked to both anomalous dissipation and intermittency through the roughness of the turbulent velocity field. 
The foundational mathematical framing of this roughness traces back to Onsager's conjecture \cite{onsager1949statistical}, whose recent resolution confirms that dissipation occurs in purely inviscid flows provided the velocity field is sufficiently rough \cite{isett2018proof,buckmaster2019onsagers}. 
 It is precisely this lack of smoothness, violating the Lipschitz continuity required for the uniqueness of particle trajectories and flow evolution, that inherently strips the governing equations of predictability, rendering the inviscid limit ill-posed and fundamentally stochastic. 
The absence of a clear deterministic selection principle in this limit suggests a second connection between the two fields: turbulent cascades may be more naturally described by singular stochastic many-body models than by purely deterministic dynamics.

These observations motivate a cross-disciplinary approach. Energy exchanges between scales can be modelled as stochastic collision processes, while the spatial hierarchy of the cascade resembles transport on a network closely related to the stochastic branching random walks often used in population dynamics~\cite{shi2015branching}. Establishing such connections may benefit both fields: for turbulence, it provides a theoretical framework grounded in statistical physics; for non-equilibrium systems, it offers a physically rich example of a flux-driven process where tools such as the renormalisation group \cite{yakhot1986renormalization,eyink1994renormalization,eyink2020renormalization,mailybaev2023spontaneous} and MFT can be applied to analyze scaling, fluctuations, and universality.

In the cascade model introduced here, energy is distributed on a dyadic tree and transferred dynamically between scales and spatial locations through stochastic events. The model depends on only three dimensionless parameters: the mixing-rate coefficient $\alpha$, controlling the relative frequency of spatial mixing events (flips) compared with inter-scale transfers; the transfer fraction $\beta$, specifying the fraction of energy exchanged in each transfer; and the downscale probability $p$, setting the mean direction of the cascade. Despite its simplicity, the model reproduces key features of turbulence, including anomalous dissipation, spatial intermittency, and spontaneous stochasticity. The remainder of this paper is organised as follows. In \S\ref{sec:model}, we derive fundamental features of the model from the KHMH equation and describe its stochastic dynamics. In \S\ref{sec:intermittency}, we present numerical results, including validation of scaling laws, characterisation of intermittency, and the emergence of log-divisibility. In \S\ref{sec:spont_stoch}, we investigate similarities with Eulerian spontaneous stochasticity by characterising upscale propagation of errors, showing scaling laws, presence of intermittent corrections and universality. Finally, in \S\ref{sec:conclusion}, we summarise our findings discuss the model's strengths and limitations, and outline future directions.

\newpage
\section{Construction of the cascade model}
\label{sec:model}

\subsection{From the KHMH equation to a discrete cascade model}
\label{subsec:KHMH}

The starting point for our model is the Kármán--Howarth--Monin--Hill (KHMH) equation, which governs the time evolution of the squared modulus of the local velocity increment $\delta \boldsymbol{u}(\boldsymbol{x}, \boldsymbol{\ell}, t) =\boldsymbol{u}(\boldsymbol{x}^+\!\!, t)-\boldsymbol{u}(\boldsymbol{x}^-\!\!, t)$, where $\boldsymbol{x}^\pm = \boldsymbol{x} \pm \boldsymbol{\ell}/2$ and $\bm u$ is a solution of the $d$-dimensional incompressible Navier--Stokes equation. The KHMH equation reads~\cite{hill2001equations,hill2002exact}:
\begin{eqnarray}
\dd_t |\delta \boldsymbol{u}|^2 + \nabla_{\boldsymbol{x}} \cdot \left[ |\delta \boldsymbol{u}|^2 \overline{\boldsymbol{u}} + 2\,\delta p\,\delta \boldsymbol{u} - \frac{\nu}{2} \nabla_{\boldsymbol{x}} |\delta \boldsymbol{u}|^2 \right] + \nabla_{\boldsymbol{\ell}} \cdot \left[ |\delta\boldsymbol{u}|^2 \delta \boldsymbol{u} - 2\nu \nabla_{\boldsymbol{\ell}} |\delta \boldsymbol{u}|^2 \right] = \nonumber \\ -2\nu \left[ |\nabla_{\boldsymbol{x}} \boldsymbol{u}(\boldsymbol{x}^+\!\!,t)|^2 + |\nabla_{\boldsymbol{x}} \boldsymbol{u}(\boldsymbol{x}^-\!\!,t)|^2 \right] + 2\,\delta \boldsymbol{f} \cdot \delta\boldsymbol{u},\label{eq:KHMH}
\end{eqnarray}
with $\overline{\boldsymbol{u}} = \frac{1}{2}[\boldsymbol{u}(\boldsymbol{x}^+\!\!, t)+\boldsymbol{u}(\boldsymbol{x}^-\!\!, t)]$, $p$ the pressure field, and $\boldsymbol{f}$ an external force concentrated at large scales. The KHMH equation generalises the classical Kármán--Howarth equation to instantaneous fluctuations of velocity increments, providing an exact local formulation of energy transfers across space and scales. In recent years, it has been used to quantify fluctuations of energy fluxes~\cite{larssen2023spatio,vassilicos2023beyond}, to establish scale-by-scale energy budgets in non-stationary turbulence~\cite{vassilicos2015dissipation,larssen2023dynamical}, to validate Kolmogorov's 1962 refined self-similarity hypothesis~\cite{lawson2019direct,yao2024forward}, and to investigate fluctuation relations in turbulent energy exchanges~\cite{yao2025lagrangian}. This local and dynamical perspective makes the KHMH equation a natural foundation for developing reduced models of turbulence, such as the one proposed here.

Equation~\eqref{eq:KHMH} can be interpreted as a conservation law in position--scale space, where spatial transport and inter-scale transfers act as fluxes, viscous dissipation as a sink, and external forcing as a source. All fluxes are local in position and scale, in the sense that they depend only on local values of the velocity field. The conserved density associated with the homogeneous part of the KHMH equation is $|\delta \boldsymbol{u}|^2$, and the corresponding extensive quantity is $\iint |\delta \boldsymbol{u}|^2 \dee\boldsymbol{\ell}\,\dee\boldsymbol{x}$. Although this quantity does not have the physical dimensions of kinetic energy, we will refer to it heuristically as the \emph{energy}, since it plays the role of the conserved quantity transported through position--scale space.

\begin{figure}[htbp]
\centering
\includegraphics[width=\textwidth]{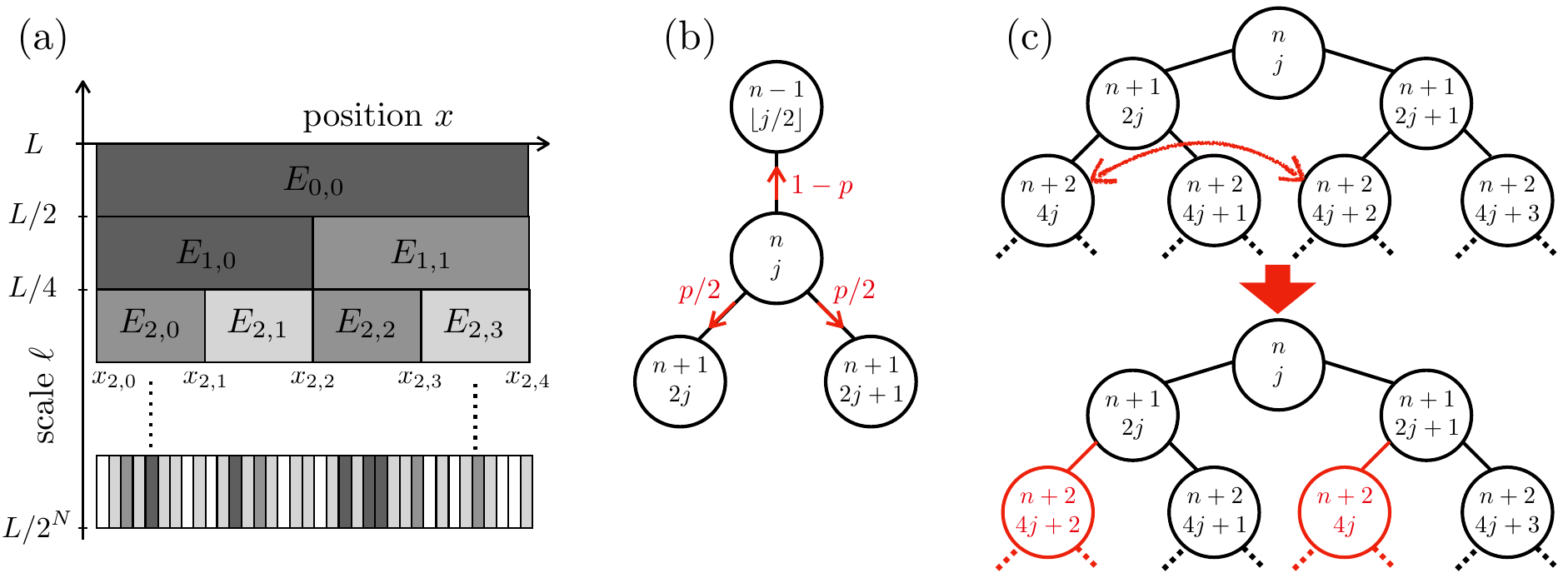}
\caption{(a)~Sketch of the dyadic discretisation in position--scale space. Each box is a node of a dyadic tree, with $n = 0,\ldots,N$ indexing the scale level and $j = 0,\ldots 2^n-1$ indexing position. $E_{n,j}$ designates the coarse-grained energy in cell $(n,j)$. (b)~Illustration of energy-transfer events between parent and daughter cells. (c)~Graphical depiction before (top) and after (bottom) a representative flip event in which two subtrees sharing the same grandparent are exchanged.}
\label{fig:discretization}
\end{figure}

To construct a discrete model, we adopt a one-dimensional representation ($d = 1$) and discretise position and scale on a dyadic tree (see Fig.~\ref{fig:discretization}a). Length scales are partitioned logarithmically as $\ell_n = L/2^n$ for $0 \leq n \leq N$. At level $n$, corresponding to scales $\ell \in [\ell_{n+1}, \ell_{n}]$, the domain is divided into $2^n$ segments of size $\ell_n$. The $j$-th cell at level $n$ is indexed by $(n, j)$, with $0 \leq j \leq 2^n - 1$. Each cell carries a coarse-grained energy $E_{n,j}$, which represents a local proxy for the velocity-increment variance averaged over the corresponding region of position--scale space. We define $E_{n,j}$ to be extensive in physical space but intensive with respect to scale-space volume. This choice allows us to identify the discrete global quantity $\sum_{n,j} E_{n,j}$ with the total spatial energy of the turbulent velocity field. We therefore construct conservative transfer dynamics that redistribute energy within the position--scale domain while preserving this sum. To obtain a minimal model, we neglect diffusive terms in the inertial range and omit pressure-driven fluxes, retaining only spatial transport and inter-scale transfers.

Spatial transport represents the advection of the local increment energy $| \delta u |^2$ by larger-scale velocity modes $\bar{u}$, commonly referred to as sweeping. We model this process through permutations of the cell energies at fixed scale, occurring on characteristic timescales associated with larger scales. Inter-scale fluxes are represented by transfers of a fraction of the local energy, controlled by a fixed parameter $\beta$. Motivated by scale locality, we restrict these transfers to adjacent levels of the tree. In the KHMH equation, the direction of inter-scale transfers depends on the sign of the velocity increment, an information that is not retained by our energy variables. We therefore introduce a parameter $p \in [0,1]$,  specifying the probability of a transfer towards smaller scales, to allow the transfer direction to fluctuate. Finally, we set the mean waiting time between successive transfers from a given cell equal to its local turnover time, thereby recovering the dimensional scaling of the energy flux.

The dyadic tree considered here is the one-dimensional instance of a broader family of hierarchical decompositions: in $d$ dimensions, each cell is naturally partitioned into $2^d$ children, yielding a quadtree for $d=2$ and an octree for $d=3$. Although the construction developed below extends to arbitrary dimension, we restrict attention to the one-dimensional case ($d=1$) for simplicity.

\subsection{A formulation in terms of a Markov jump process}
\label{subsec:markov}

We interpret the local turbulent energy exchanges between neighboring cells as stochastic reaction events, conceptually mapping the continuous KHMH flux dynamics onto a continuous-time Markov jump process on the dyadic tree. This discretisation captures the local energy content of coarse-grained velocities at the price of sacrificing exact directional information about the fluxes.

To represent these fluctuations in a minimal way, we choose the direction of each transfer randomly and transfer a fixed fraction of the local energy at each event. Events occur at state-dependent rates determined by the local energy content. Specifically, the characteristic update rate associated with cell $(n,j)$ is
\begin{equation}
\lambda_{n,j} = E_{n,j}^{1/2}/\ell_n^{\sigma}, \qquad \sigma = d/2 + 1 = 3/2.
\end{equation}
Since $E_{n,j}$ is extensive in physical space, dimensional considerations give $E_{n,j} \sim \ell_n^d(\delta u_n)^2$, where $\delta u_n$ denotes a characteristic velocity increment at scale $\ell_n$. The update rate thus scales as $\lambda_{n,j} \sim \delta u_n/\ell_n$, which is the natural eddy-turnover frequency at that scale. Consequently, more energetic cells evolve faster at a given scale, while smaller-scale cells typically update more frequently, reflecting the decrease in turnover time along the cascade.

The dynamics consists of two types of stochastic events:
\begin{itemize}
\item\textbf{Inter-scale transfers:} at rate $\lambda_{n,j}$, cell $(n,j)$ transfers a fixed fraction $\beta$ of its energy either downscale, to one of its two children, or upscale, to its parent (see Fig.\ref{fig:discretization}b). The total probability of a downscale transfer is $p$, with each child selected with probability $p/2$. An upscale transfer occurs with probability $1-p$. The parameter $p$ controls the directional bias of transfer events:  $p > 1/2$ favours a forward (downscale) cascade, while $p < 1$ allows partial backscatter. This stochastic choice represents, at the level of energy variables, the fluctuating direction of interscale transfer in turbulent flows.\\
\item\textbf{Spatial fluxes (flips):} at rate $\alpha \lambda_{n,j}$, cell $(n,j)$ swaps the subtrees rooted at two of its four grandchildren, selecting a pair uniformly from the $\binom{4}{2} = 6$ possible pairs (see Fig.\ref{fig:discretization}c). These events preserve the total energy at each scale level while redistributing it spatially, thereby mimicking the advection and rearrangement of turbulent structures across neighbouring regions. The parameter $\alpha$ sets the relative rate of flips and interscale transfers.
\end{itemize}

Dissipation and forcing are not modelled explicitly but enter through boundary conditions in scale space. The root node at $\ell_0 = L$ is maintained at a fixed energy $E_{0,0} = E_0$, providing a continuous large-scale energy reservoir. At the opposite end of the cascade $\ell_N = L/2^N$, transfers from level $N$ are allowed only towards a virtual level $N+1$ whose energy is fixed to zero. Energy reaching this boundary is irreversibly removed from the system. The dyadic tree is therefore coupled to two reservoirs, a source $E_{0,0} = E_0$ at the largest scale and a sink $E_{N+1,j} = 0$ for all $j = 0, \ldots, 2^{N+1}-1$ at the smallest scale.

Rescaling space and time with the system size $L$ and the large-eddy turnover time $L^{\sigma}/\sqrt{E_0}$, respectively, casts the model in non-dimensional form with $E_{0,0} = 1$. It then depends only on three control parameters: the mixing-rate coefficient $\alpha \geq 0$, which sets the relative frequency of flip events compared to inter-scale transfers; the transfer fraction $\beta \in (0,1)$, which specifies the fraction of energy exchanged during each transfer event; and the downscale probability $p \in [0,1]$, which determines the mean direction of the cascade. The Markovian dynamics on the dyadic tree is summarised in Table~\ref{tab:operations}.

\begin{table}[h]
\caption{Summary of update events on the dyadic tree, with the corresponding operations and rates. The local turnover time is $\tau_{n,j} = \ell_n^{3/2}/E_{n,j}^{1/2}$.}
\label{tab:operations}
\centering
\begin{tabular}[t!]{rllll}
\toprule
\multicolumn{2}{l}{\textbf{Designation}}  & \multicolumn{2}{c}{\textbf{Operation in state space}} & \textbf{Rate}\\
\midrule
\multicolumn{5}{l}{Transfers:\hfill $(E_{n,j},E_{n'\!,j'}) \mapsto ((1-\beta)E_{n,j},E_{n'\!,j'}+\beta E_{n,j})$}\\[4pt]
\ldelim[{2.9}{0pt} & $\mathcal{T}_{n,j}^{\rm u}$ upscale & $n'= n-1$ & $j'= \lfloor{j}/{2}\rfloor$ & $\lambda^{\rm u}_{n,j}=(1-p)/\tau_{n,j}$ \\[0pt]
        & $\mathcal{T}_{n,j}^{\rm l}$ down left & $n'= n+1$ & $j'= 2j$ & $\lambda^{\rm l}_{n,j}=p/(2\tau_{n,j})$ \\[0pt]
        & $\mathcal{T}_{n,j}^{\rm r}$ down right & $n'= n+1$ & $j'= 2j+1$ & $\lambda^{\rm r}_{n,j}=p/(2\tau_{n,j})$ \\[4pt]
\midrule
\multicolumn{5}{l}{Flips:\hfill swap subtrees rooted at $(n+2,k)$ and $(n+2,k')$}\\[4pt]
\ldelim[{6.1}{0pt} & $\mathcal{F}_{n,j}^{\rm L}$ intra-left & $k = 4j$ & $k'=4j+1$ & $\lambda^{\rm l\:w
}_{n,j} = \alpha/(6\tau_{n,j})$ \\[0pt]
        & $\mathcal{F}_{n,j}^{\rm R}$ intra-right & $k = 4j+2$ & $k'=4j+3$ & $\lambda^{\rm r}_{n,j} = \alpha/(6\tau_{n,j})$ \\[0pt]
        & $\mathcal{F}_{n,j}^{\rm ll}$ left-left & $k = 4j$ & $k'=4j+2$ & $\lambda^{\rm ll}_{n,j} = \alpha/(6\tau_{n,j})$ \\[0pt]
        & $\mathcal{F}_{n,j}^{\rm lr}$ left-right & $k = 4j$ & $k'=4j+3$ & $\lambda^{\rm lr}_{n,j} = \alpha/(6\tau_{n,j})$ \\[0pt]
        & $\mathcal{F}_{n,j}^{\rm rl}$ right-left & $k = 4j+1$ & $k'=4j+2$ & $\lambda^{\rm rl}_{n,j} = \alpha/(6\tau_{n,j})$ \\[0pt]
        & $\mathcal{F}_{n,j}^{\rm rr}$ right-right & $k = 4j+1$ & $k'=4j+3$ & $\lambda^{\rm rr}_{n,j} = \alpha/(6\tau_{n,j})$ \\[4pt]
\bottomrule
\end{tabular}
\end{table}

The stochastic dynamics is simulated by constructing c\`adl\`ag, piecewise constant, trajectories by means of the Gillespie stochastic simulation algorithm~\cite{gillespie1976general}. At any given time, the rates of all admissible transfer and flip events are computed from the current state of the tree. The waiting time to the next event is then drawn from an exponential distribution with parameter equal to the sum of all rates, and the event itself is selected with probability proportional to its individual rate. After the corresponding update is applied, all affected rates are recomputed and the procedure is repeated. This event-driven approach generates statistically exact trajectories of the continuous-time Markov jump process and avoids the time-discretisation errors associated with fixed-step schemes.

\subsection{Master equation, stationary state, and average flux balance}
\label{subsec:master}

The state of the system is fully determined by the vector $\boldsymbol{\mathcal{E}} := (E_{1,0}, E_{1,1}, E_{2,0}, \ldots, E_{N,2^{N}-1})$ of dimension $2^{N+1} - 2$. We exclude the fixed root $E_{0,0}=1$ and the finest-scale level $E_{N+1,j} = 0$, which are treated as boundary values. The Markov jump process governing the energy evolution on the dyadic tree is fully characterised by its infinitesimal generator $\mathcal{L}$, which decomposes as $\mathcal{L} = \mathcal{L}_{\mathrm{tr}} + \mathcal{L}_{\mathrm{fl}}$, separating contributions from inter-scale transfers and from flips:
\begin{equation}
\label{eq:inf_gen}
	(\mathcal{L}_{\text{tr}}\,f)[\boldsymbol{\mathcal{E}}] = \!\sum_{n,j} \hspace{-17pt}\sum_{\qquad\rm k\in\{ u,l,r\}} \hspace{-17pt}\lambda_{n,j}^{\rm k}\!\left[ f[\mathcal{T}_{n,j}^{\,\rm k}\boldsymbol{\mathcal{E}}] - f[\boldsymbol{\mathcal{E}}]\right]\!, \quad
	(\mathcal{L}_{\text{fl}}\,f)[\boldsymbol{\mathcal{E}}] = \!\sum_{n,j}  \hspace{-47pt} \sum_{\qquad\qquad\quad\ \rm k\in\{ L,R,ll,lr,rl,rr\}} \hspace{-44pt} \lambda_{n,j}^{\rm k}\!\left[ f[\mathcal{F}_{n,j}^{\,\rm k}\boldsymbol{\mathcal{E}}] - f[\boldsymbol{\mathcal{E}}]\right]\!,
\end{equation}
with the operations and rates given in Table~\ref{tab:operations}. Boundary terms are constructed by adapting the evolution operations to the prescribed conditions at $n=0$ and $n=N+1$. These generators encode the rates of transitions into and out of state $\boldsymbol{\mathcal{E}}$ through energy transfers and flips, respectively. The probability density $P[\boldsymbol{\mathcal{E}}, t]$ of being in state $\boldsymbol{\mathcal{E}}$ at time $t$ evolves according to the continuous-time master equation
\begin{equation}
\label{eq:master}
\frac{\dee}{\dee t} P[\boldsymbol{\mathcal{E}}, t] = \mathcal{L}_{\text{tr}}^* P[\boldsymbol{\mathcal{E}}, t] + \mathcal{L}_{\text{fl}}^* P[\boldsymbol{\mathcal{E}}, t],
\end{equation}
where $\mathcal{L}_{\text{tr}}^*$ and $\mathcal{L}_{\text{fl}}^*$ are the adjoints of the transfer and flip generators:
\begin{eqnarray}
	(\mathcal{L}_{\text{tr}}^*\,g)[\boldsymbol{\mathcal{E}}] &=& \!\sum_{n,j} \hspace{-17pt}\sum_{\qquad\rm k\in\{ u,l,r\}} \hspace{-17pt}\left[ (1-\beta)^{-1}(\mathcal{T}_{n,j}^{\,\rm k})^{\scriptscriptstyle -1}(\lambda_{n,j}^{\rm k}\,g[\boldsymbol{\mathcal{E}}]) - \lambda_{n,j}^{\rm k}\,g[\boldsymbol{\mathcal{E}}]\right], \label{eq:inf_gen_adj_trans} \\
	(\mathcal{L}_{\text{fl}}^*\,g)[\boldsymbol{\mathcal{E}}] &=& \!\sum_{n,j}  \hspace{-47pt}\sum_{\qquad\qquad\quad\ \rm k\in\{ L,R,ll,lr,rl,rr\}} \hspace{-44pt} \!\left[ (\mathcal{F}_{n,j}^{\,\rm k})^{\scriptscriptstyle -1}(\lambda_{n,j}^{\rm k}\,g[\boldsymbol{\mathcal{E}}]) - \lambda_{n,j}^{\rm k}\,g[\boldsymbol{\mathcal{E}}]\right]\!. \label{eq:inf_gen_adj_flip}
\end{eqnarray}

The infinitesimal generator gives the time evolution of the average of any observable of the system state $\boldsymbol{\mathcal{E}}$. Because flips conserve the energy at every scale level individually, they do not contribute explicitly to the evolution of observables that involve a sum over all nodes at a given scale. This is the case for the $q$-th order moment
\begin{equation}
	M_q(n,t) := \frac{1}{2^n}\sum_{j=0}^{2^n-1}\left\langle E_{n,j}^q(t)\right\rangle,
	\label{eq:def_mom_E}
\end{equation}
which in our setting is the analogue of the velocity structure function of order $q/2$. Its evolution is governed by
\begin{align}
\frac{\dee}{\dee t} M_q(n,t) = & \frac{1}{2^n}\sum_{j=0}^{2^n-1} \frac{p}{2\ell_{n-1}^{3/2}} \left\langle  E_{n-1,\lfloor j/2\rfloor}^{1/2} \left[(E_{n,j}+\beta E_{n-1,\lfloor j/2\rfloor})^q - E_{n,j}^q\right]\right\rangle \nonumber\\
& + \frac{1}{2^n}\sum_{k=0}^{2^{n+1}-1} \frac{1-p}{\ell_{n+1}^{3/2}} \left\langle  E_{n+1,k}^{1/2} \left[ (E_{n,\lfloor k/2 \rfloor}+\beta E_{n+1,k})^q-E_{n,\lfloor k/2 \rfloor}^q\right]\right\rangle \nonumber\\
& + \frac{1}{2^n}\sum_{j=0}^{2^n-1} \frac{1}{\ell_{n}^{3/2}} \left[(1-\beta)^q-1\right] \left\langle  E_{n,j}^{q+1/2}\right\rangle . \label{eq:eqmom}
\end{align}
On the right-hand side, the first line gathers downscale transfers from level $n-1$ to $n$, the second collects upscale transfers from level $n+1$ to $n$, and the third accounts for all transfers leaving level $n$. For general $q$, this equation involves correlations between energies at successive scale levels. The case $q = 1$, which expresses energy conservation, closes on the moments themselves and yields
\begin{equation}
	\frac{\dee}{\dee t} M_1(n,t) =  \frac{p\beta}{2\ell_{n-1}^{3/2}} M_{3/2}(n-1,t) + \frac{2(1-p)\beta}{\ell_{n+1}^{3/2}} M_{3/2}(n+1,t) - \frac{\beta}{\ell_{n}^{3/2}} M_{3/2}(n,t),
\label{eq:KH_analog}
\end{equation}
for $1 \leq n \leq N$, with boundary conditions $M_{3/2}(0,t) = 1$ and $M_{3/2}(N+1,t) = 0$. Equation~\eqref{eq:KH_analog} expresses the evolution of the scale-averaged energy as the net balance between incoming and outgoing transfers across neighbouring scale levels. It therefore plays a role analogous to the Kármán--Howarth equation in hydrodynamic turbulence. The quantity $M_{3/2}$ appears naturally because the transfer rates are proportional to the local turnover frequency $E_{n,j}^{1/2}/\ell_n^{3/2}$. Remarkably, restricting to the steady state, this equation becomes a closed constraint in terms of $M_{3/2}$, allowing an explicit determination of the stationary fluxes throughout the cascade.

\begin{figure}[tbp]
\centering
\begin{subfigure}[b]{0.48\textwidth}
\includegraphics[width=\textwidth]{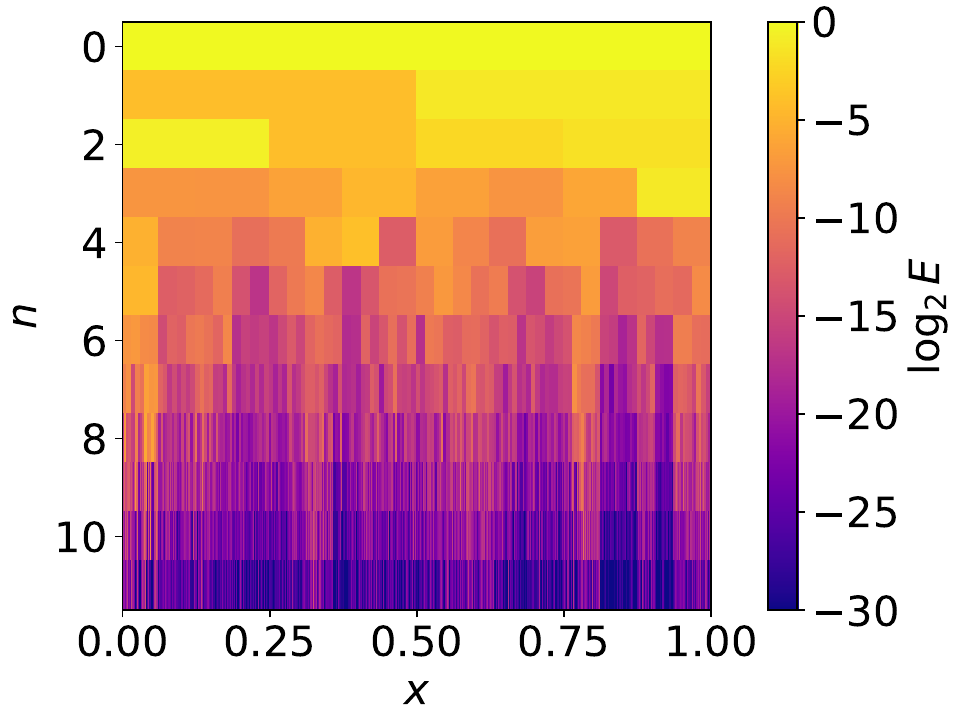}
\caption{\label{fig:snap_tree}}
\end{subfigure}
\hfill
\begin{subfigure}[b]{0.48\textwidth}
\includegraphics[width=\textwidth]{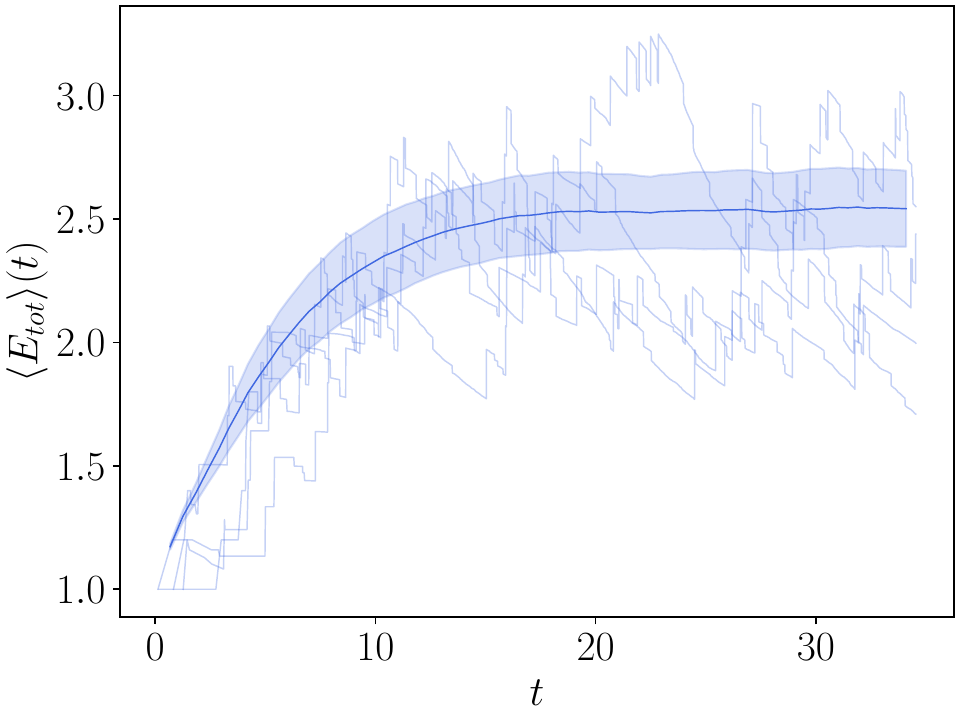}
\caption{\label{fig:energy_time}}
\end{subfigure}
\caption{Statistical steady state. (a) Typical configuration of the tree for $N=12$, $\beta = 0.6$, $\alpha = 0$, and $p = 2/3$ in the out-of-equilibrium statistically stationary state. 
(b) Time evolution of the total energy for $N = 7$, $\beta = 0.2$, and $\alpha = 0$. The solid thick line shows the energy averaged over an ensemble of $\sim 1000$ realizations, while the thin line shows a single realization and the shaded region the standard deviation.  }
\label{fig:steady_state}
\end{figure}
Typical realisations of the stochastic cascade are shown in Figure~\ref{fig:steady_state}. Figure~\ref{fig:snap_tree} displays a snapshot of the energy distribution on the dyadic tree. The energy is strongly heterogeneous across both scale and position, with intense localised branches coexisting with extended regions of weak activity. Such fluctuations arise naturally from the multiplicative and stochastic nature of the transfer process and already reveal the intermittent character of the cascade. Despite these large fluctuations, ensemble-averaged quantities rapidly converge towards statistically stationary values. Figure~\ref{fig:energy_time} shows the evolution of the total energy $E_{\rm tot}(t)=\sum_{n=1}^{N}\sum_{j=0}^{2^n-1} E_{n,j}(t)$
for $N=7$, $\beta=0.2$, and $\alpha=0$. After a short transient, the ensemble average reaches a plateau, while individual realisations continue to exhibit strong fluctuations associated with sporadic large transfer events.

More generally, our numerical simulations provide evidence that, for each finite tree depth $N$, the Markov jump process defined above admits a unique statistical steady state.  In particular, after sufficiently long times, no dependence on the initial condition is observed at the level of the measured stationary statistics.

This behaviour can be understood within the standard Harris--Lyapunov framework for Markov processes~\cite{meyn2009markov,hairer2011yet,hairer2021convergence}. Since the cascade process has a continuous state space, irreducibility should be understood in the following sense: starting from any admissible state $\boldsymbol{\mathcal{E}}_0$ , the process can reach any neighbourhood of any other state $\boldsymbol{\mathcal E}$ belonging to the same communicating class with positive probability in finite time. For finite $N$, this is a consequence of the connectivity of the allowed events on the tree. Downscale transfers move energy from a parent to its children, upscale transfers move energy back from children to their parent, and flips exchange energy between neighbouring branches. Thus, provided the corresponding rates are non-degenerate, energy can be transported between any two sites through a finite sequence of admissible events.

The second ingredient is to construct a Lyapunov function that controls the escape of probability mass to infinity. A natural candidate is a weighted sum of energies, $V(\boldsymbol{\mathcal{E}}) = \sum_{n=1}^{N} w_n \sum_{j=0}^{2^n-1} E_{n,j}$, with positive weights $w_n$ decreasing with $n$.  Though $w_n$ is decreasing with $n$, it can be chosen so that $w_n 2^n$ is an increasing function of $n$. Thus the weights penalise configurations with large energies stored at small scales where the jump rates are largest and where loss of tightness could occur. For a conservative transfer of an amount $\Delta E$  from level $n$ to level $m$, the increment of $V$ is $\Delta V=(w_m-w_n)\Delta E$. Hence downscale transfers decrease $V$, upscale transfers increase it, while flips leave $V$ unchanged. Dissipation gives a negative contribution proportional to $w_N$, whereas forcing acts only at the largest scales. Choosing the weights to decrease sufficiently fast with $n$ results in a Foster--Lyapunov bound of the form $\mathcal{L} V(\boldsymbol{\mathcal{E}}) \leq c_0-c_1 V(\boldsymbol{\mathcal{E}})$ for suitable constants $c_0,c_1>0$. Such an estimate rules out explosion and prevents the process from escaping to infinity.

Applying this mechanism to a discrete-time skeleton of the continuous-time jump process, the Lyapunov estimate gives recurrence of compact sub-level sets of $V$, while irreducibility of the cascade dynamics provides the required small-set condition. Harris' theorem then gives positive Harris recurrence, existence of an invariant probability measure, and uniqueness within the communicating class. This provides the natural mathematical explanation for the unique stationary state observed in the simulations.

The simplest property of the stationary state results from equation~\eqref{eq:KH_analog}, dropping the temporal derivatives, the equation reduces to the scale-by-scale flux balance
\begin{equation}
	2^{-5/2}p\,M_{3/2}(n-1) + 2^{5/2}(1-p)\,M_{3/2}(n+1) - M_{3/2}(n) = 0.
\label{eq:kirchhoff}
\end{equation}
This relation can be interpreted as a discrete Kirchhoff law on the scale hierarchy: at each level, the incoming flux from neighbouring scales exactly balances the outgoing flux. Together with the boundary conditions at $n=0$ and $n=N+1$, it completely determines the stationary transfer of energy across the cascade. The linear recurrence~\eqref{eq:kirchhoff} integrates to
\begin{equation}
	M_{3/2}(n)  = \frac{\lambda_+^{N+1} \lambda_-^n - \lambda_-^{N+1} \lambda_+^n}{\lambda_+^{N+1}-\lambda_-^{N+1}}, \text{ with } \lambda_- = 2^{-5/2} \text{ and } \lambda_+ = 2^{-5/2}\frac{p}{1-p}.
\label{eq:M32_solution}
\end{equation}
Remarkably, the average scale-by-scale fluxes are independent of both the flip rate $\alpha$ and the transfer fraction $\beta$. The former reflects the conservative nature of flips at fixed scale level, while the latter follows from the exact closure available at $q=1$, for which $\beta$ factors out of the balance equation.

When downscale transfers are favoured, namely for $p>1/2$, one has $\lambda_-<\lambda_+$ and Equation~\eqref{eq:M32_solution} reduces in the inertial-range limit $n\ll N$ to
\begin{equation}
M_{3/2}(n)\simeq \lambda_-^n=\ell_n^{5/2}.
\label{eq:fourfiths_analog}
\end{equation}
This scaling law is the unique scale-invariant solution of the stationary balance~\eqref{eq:kirchhoff} that satisfies the large-scale boundary condition. It corresponds to a constant average transfer of energy across scale levels and therefore plays, within the present model, the role occupied by Kolmogorov's $4/5$ law in hydrodynamic turbulence. It also implies the same scaling of velocity increments. Indeed, in the one-dimensional version of the model, the energy variable scales as $E_{n,j}\sim \ell_n\,\delta u_n^2$, so that Equation~\eqref{eq:fourfiths_analog} yields $\langle|\delta u_n|^3\rangle\sim \ell_n$. The analogy is nevertheless limited by the fact that the model retains only positive energy variables and therefore does not encode the sign of velocity increments. In particular, it cannot reproduce the negative skewness of longitudinal velocity increments that characterises the direct energy cascade of three-dimensional turbulence.

\begin{figure}[htbp]
\centering
\begin{subfigure}[b]{0.48\textwidth}
\includegraphics[width=\textwidth]{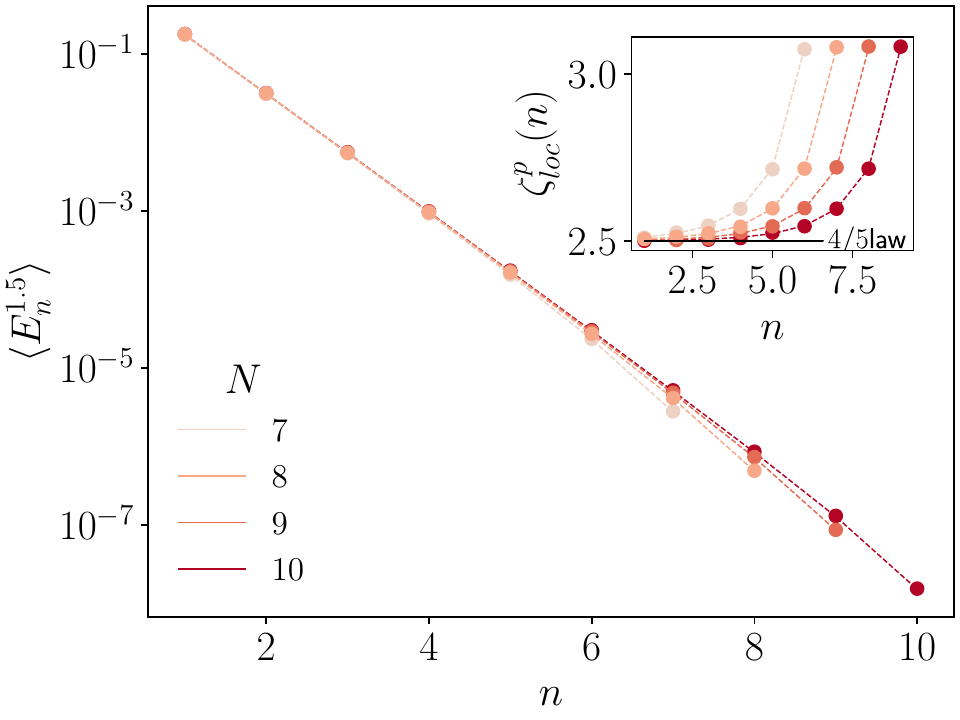}
\caption{\label{fig:spectrum_1.5}}
\end{subfigure}
\hfill
\begin{subfigure}[b]{0.48\textwidth}
\includegraphics[width=\textwidth]{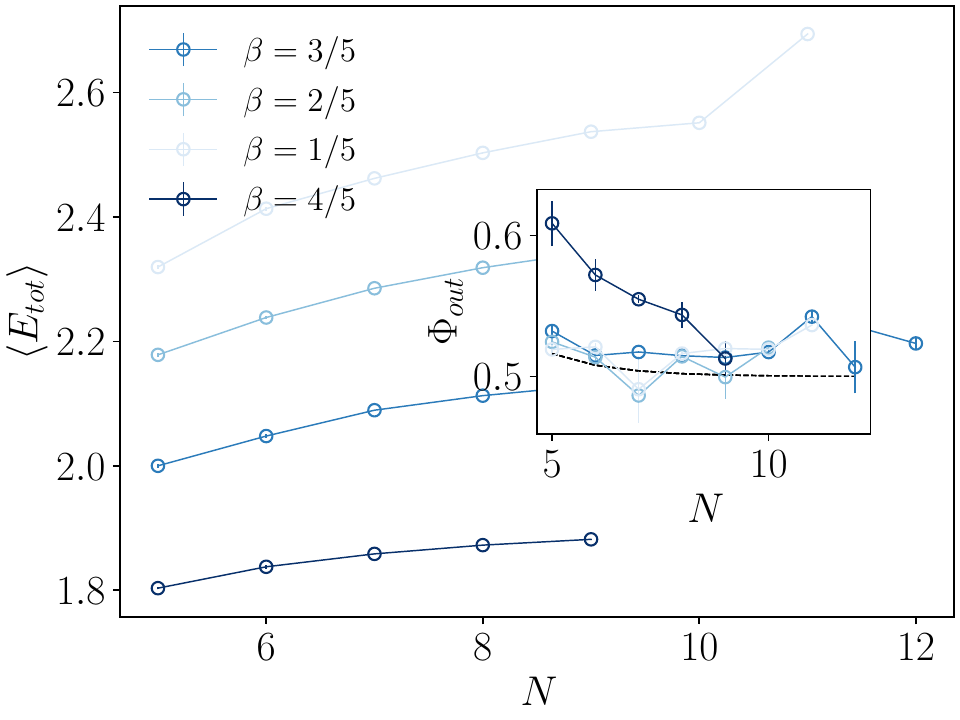}
\caption{\label{fig:energy_N}}
\end{subfigure}
\caption{Effect of $N$ and $\beta$. (a) Scaling of $\avg{E^{3/2}}_n$ with $\ell_n$. The dashed lines indicate the prediction \eqref{eq:M32_solution}. The inset shows the associated local slopes (logarithmic derivatives) $\zeta_{3/2}^{\rm loc}(\ell) = -{\rm d}\log \avg{E^{3/2}}_n/{\rm d}\log{\ell_n}$. (b) Dependence of the average total energy on the system size $N$. The inset shows the average energy dissipation (defined as downscale transfers at the lowest scale level) as a function of the system size $N$. All simulations are run for $p = 2/3$ and $\alpha = 0$.}
\label{fig:scaling}
\end{figure}
Figure~\ref{fig:spectrum_1.5} compares the exact prediction~\eqref{eq:M32_solution} with numerical measurements of $M_{3/2}(n)$. Excellent agreement is observed over the full range of accessible scales and for all system sizes considered. Deviations from the asymptotic $\ell_n^{5/2}$ scaling appear only near the smallest scales, where the influence of the absorbing boundary becomes significant. The corresponding local slopes converge towards $-5/2$ over an increasingly broad range of scales as $N$ increases, providing direct numerical confirmation of the exact flux law~\eqref{eq:M32_solution}.

Remarkably, neither the exponent $5/2$ appearing in Equation~\eqref{eq:fourfiths_analog} nor its prefactor depends on the parameter $p$. The downscale transfer probability enters only through the subleading terms $\propto \lambda_+^n$ in the exact flux formula~\eqref{eq:M32_solution} and thus primarily influences the near-dissipative range. These finite-size corrections are controlled by the boundary conditions imposed at the smallest scales, whereas the leading inertial-range scaling is independent of the details of the dissipative mechanism. In particular, replacing the absorbing condition $M_{3/2}(N+1) = 0$ by the scale-invariant outflow condition  $M_{3/2}(N+1) = \lambda_-^{N+1}$ removes the dissipative boundary layer and extends the inertial-range scaling down to the smallest resolved scale. This observation is reminiscent of large-eddy simulation closures, where suitable subgrid-scale models are designed to minimise finite-resolution effects while preserving inertial-range statistics.

A global energy budget is obtained by summing the local balance \eqref{eq:KH_analog} over all scale levels. It reads
\begin{equation}
\frac{\dee}{\dee t} \langle E_{\rm tot} \rangle = 	\frac{\dee}{\dee t} \sum_{n=1}^N 2^n\,M_1(n,t) = \varepsilon^\text{(i)} - \varepsilon^\text{(d)}_0 - \varepsilon^\text{(d)}_N,
\end{equation}
where $\varepsilon^\text{(i)} = p\,\beta$ corresponds to the average energy injection rate associated to downscale transfers from $n=0$ to the next scale level, $\varepsilon^\text{(d)}_0 = 2^{5/2} (1-p)\,\beta\,M_{3/2}(1)$ is the average dissipation rate due to upscale transfers from level $n=1$, and $\varepsilon^\text{(d)}_N = \ell_N^{-5/2} p\,\beta\,M_{3/2}(N)$ is the average dissipation rate at the smallest scale. Using the exact solution \eqref{eq:M32_solution} for the flux, one obtains
\begin{equation}
	\frac{\varepsilon^\text{(d)}_0}{\varepsilon^\text{(i)}} =  \frac{r^{N}-1}{r^{N+1}-1} ,\ \quad \quad
	\frac{\varepsilon^\text{(d)}_N}{\varepsilon^\text{(i)}} =  \frac{r^{N+1}-r^{N}}{r^{N+1}-1} \quad \mbox{with} \quad r = \frac{p}{1-p}.
\end{equation}
These exact balances show that, with the forcing protocol adopted here, dissipation occurs both at the largest and at the smallest scales. When $p>1/2$, one has $r>1$ and both contributions remain finite as $N\to\infty$: $\varepsilon^\text{(d)}_0/\varepsilon^\text{(i)} \to 1/p-1$ and $\varepsilon^\text{(d)}_N/\varepsilon^\text{(i)} \to 2-1/p$. The persistence of a finite dissipation rate is a direct manifestation of anomalous dissipation. In the present model, this anomaly originates from the continual transfer of energy towards arbitrarily small scales, where it is removed through the absorbing boundary condition.

Figure \ref{fig:energy_N} shows the dependence of the total energy and dissipation on the system size $N$. The total energy exhibits an exponential decay to its asymptotic value, with a non-trivial dependence on $\beta$, as shown in the left inset. The right inset shows the output flux, which exhibits large fluctuations and error bars, making it difficult to distinguish a clear trend.

Remarkably, neither the average flux balance~\eqref{eq:kirchhoff} nor its scale-invariant solution~\eqref{eq:fourfiths_analog} depends on the transfer fraction $\beta$ or on the flip rate $\alpha$. These parameters therefore do not affect the mean cascade dynamics. Their influence appears only through fluctuations around the mean flux and hence through the intermittent properties of the cascade, which are the focus of the next section.

\section{Intermittency}
\label{sec:intermittency}

\subsection{Anomalous scaling of energy moments}
\label{subsec:anomalousscaling}

Intermittency is a hallmark of fully developed turbulence. It manifests itself through rare but intense fluctuations of the energy transfer across scales and leads to a breakdown of Kolmogorov's 1941 (K41) self-similar description. In the present stochastic cascade model, the analogue of K41 scaling follows from the exact flux law described in previous section. If fluctuations are neglected and the energy is distributed uniformly among the $2^n$ cells at scale level $n$, one obtains the deterministic solution $E_{n,j}= [M_{3/2}(n)]^{2/3}$. Using the exact scaling $M_{3/2}(n) \simeq \ell_n^{5/2}$ given by the 4/5-law analog \eqref{eq:fourfiths_analog} then yields $E_{n,j}^q \simeq \ell_n^{5q/3}$ and $M_q(n) \simeq \ell_n^{5q/3}$, corresponding to the self-similar prediction $\zeta_q^{\rm(K41)}=5q/3$. This regime is recovered when successively taking the limits $N\to\infty$ and  $\beta\to0$. Individual transfer events then become infinitesimally weak and the stochastic dynamics converges towards its deterministic mean-field behaviour.

Intermittency corresponds to departures from this self-similar picture. In the present model it is reflected by a scale-dependent broadening of the energy distribution and by anomalous scaling of the stationary moments $M_q(n) \propto \ell_n^{\zeta_q}$. The exponents $\zeta_q$ deviate from the linear prediction $\zeta_q^{\rm(K41)}$ while still satisfying the exact constraint $\zeta_{3/2}=5/2$ imposed by the stationary flux balance. Since intermittency is already present when $\alpha=0$, we first focus on this simplest situation and fix $p=2/3$. The influence of the parameters $\alpha$ and $p$ will be discussed later.

\begin{figure}[htbp]
\centering
\begin{subfigure}[b]{0.32\textwidth}
\includegraphics[width=\textwidth]{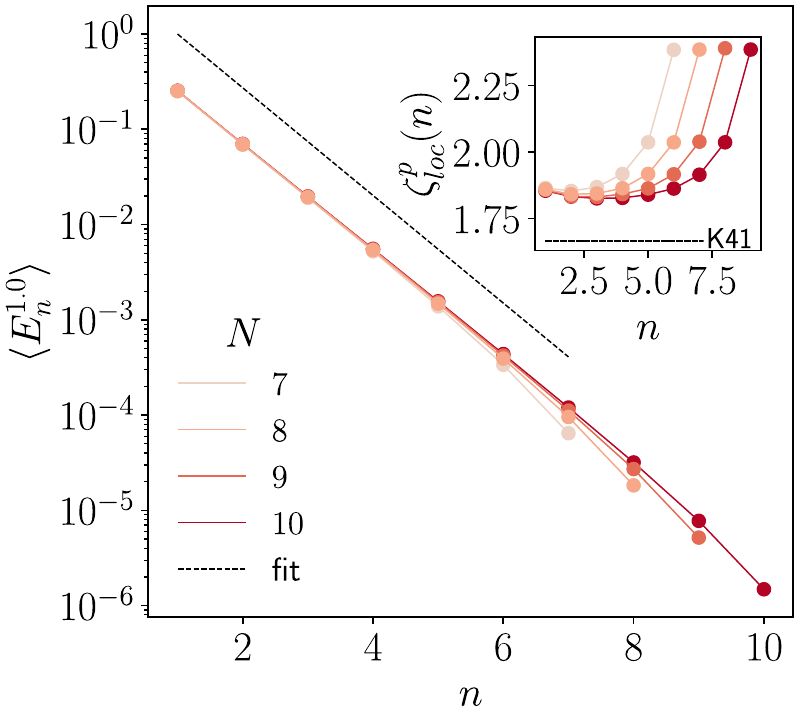}
\caption{$q=1$\label{fig:scaling_mom1}}
\end{subfigure}
\
\begin{subfigure}[b]{0.32\textwidth}
\includegraphics[width=\textwidth]{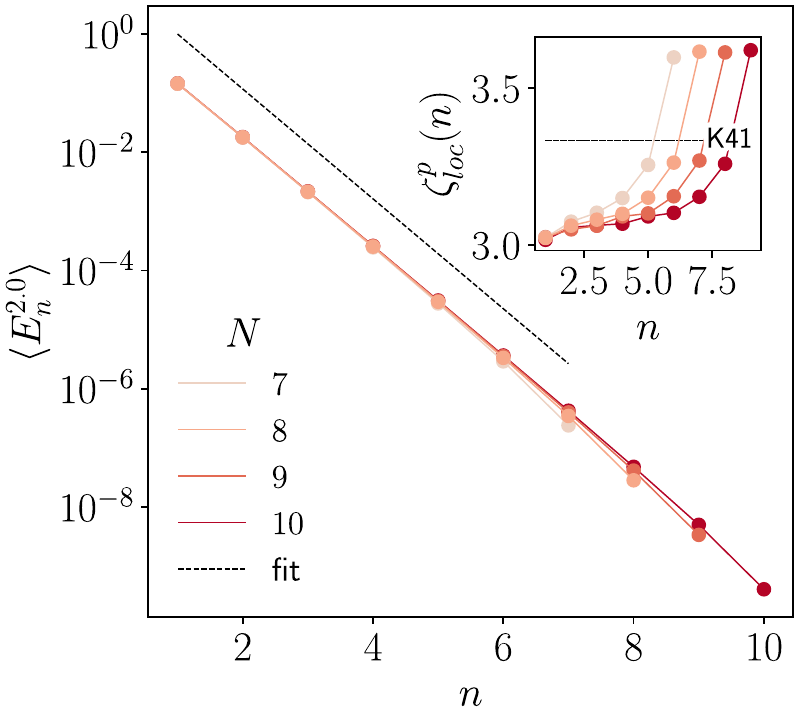}
\caption{$q=2$\label{fig:scaling_mom2}}
\end{subfigure}
\
\begin{subfigure}[b]{0.32\textwidth}
\includegraphics[width=\textwidth]{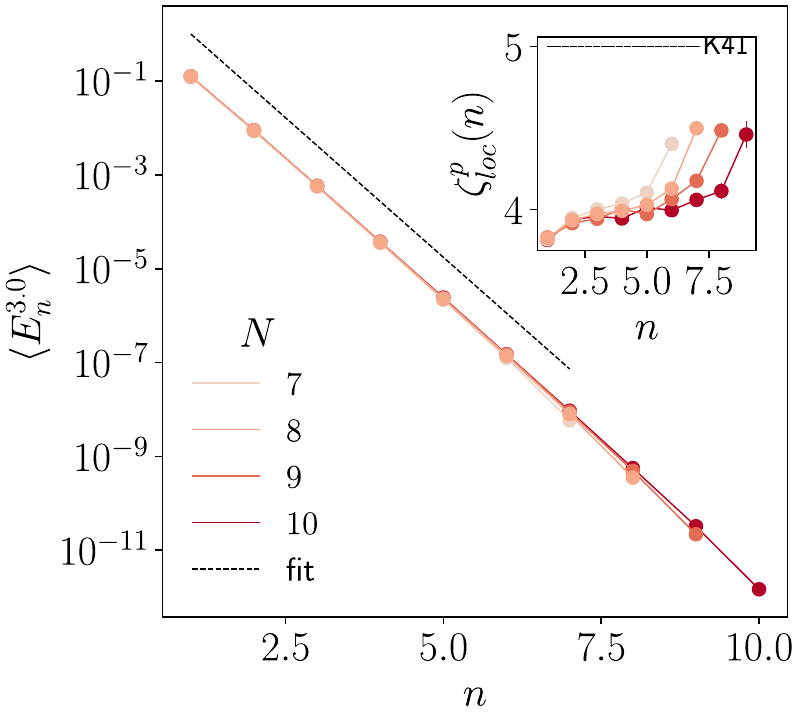}
\caption{$q=3$\label{fig:scaling_mom3}}
\end{subfigure}
\caption{Scale dependence of the energy moments $M_q(n) = \langle E_{n,j}^q\rangle$ for (a) $q=1$, (b) $q=2$, and (c) $q=3$ for parameters values $\alpha=0$, $\beta=3/5$, $p=2/3$, and $N = 7,\ldots,10$. Plots show a distinct range of scale levels where they behave as power laws (dotted lines show fits). The insets show the corresponding local slopes $\zeta_q^{\rm loc}(\ell) = -{\rm d}\log M_q(n)/{\rm d}\log{\ell_n}$. Horizontal dashed lines show the self-similar behaviour $\zeta_q = 5q/3$.}
\label{fig:moments_scaling}
\end{figure}
Figure~\ref{fig:moments_scaling} shows the scale dependence of the moments $M_q(n)$ for $q=1$, $2$, and $3$ obtained with $\alpha=0$ and $\beta=3/5$. All moments exhibit clear power-law behaviour over an extended inertial range that broadens as the system size $N$ increases. The associated local slopes converge towards well-defined asymptotic values, providing strong evidence for the existence of scaling exponents $\zeta_q$ independent of $N$. More importantly, these exponents differ significantly from the self-similar predictions $\zeta_1^{\rm(K41)}=5/3$, $\zeta_2^{\rm(K41)}=10/3$, and $\zeta_3^{\rm(K41)}=15/3$. The discrepancy becomes increasingly pronounced as the order $q$ increases, indicating that intense fluctuations dominate the high-order statistics. This nonlinear dependence of $\zeta_q$ on $q$ is the signature of intermittency in the present model.

\begin{figure}[htbp]
\centering
\begin{subfigure}[b]{0.48\textwidth}
\includegraphics[width=\textwidth]{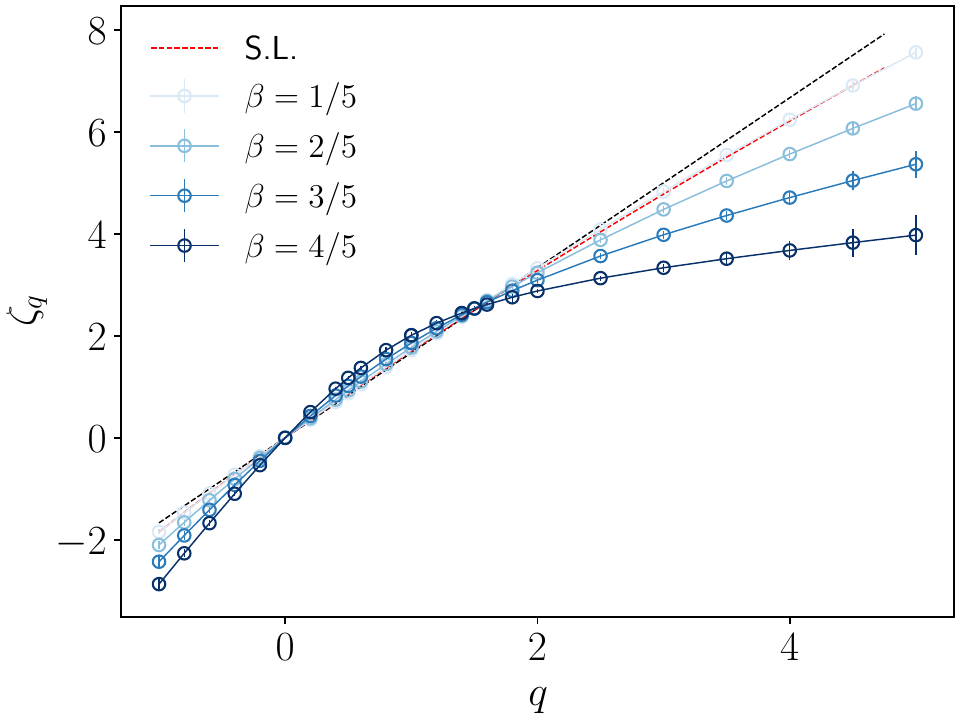}
\caption{$\alpha=0$, $N=9$\label{fig:scaling_mom_N8}}
\end{subfigure}
\hfill
\begin{subfigure}[b]{0.48\textwidth}
\includegraphics[width=\textwidth]{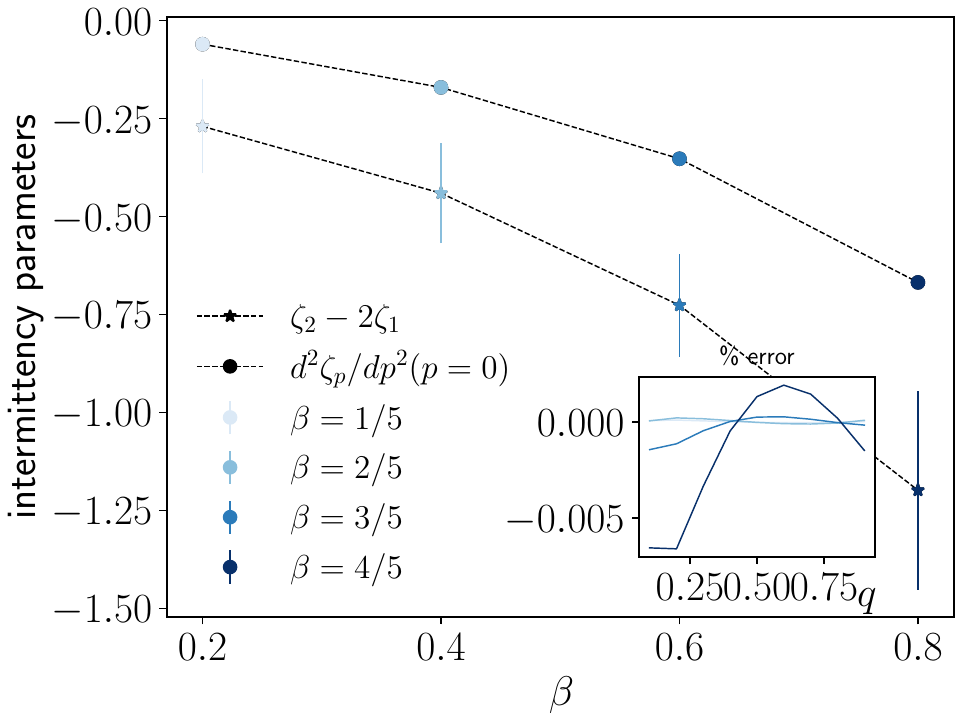}
\caption{$\alpha=0$, varying $\beta$, $N=9$\label{fig:intermittency_fn_beta}}
\end{subfigure}
\caption{(a) Scaling exponents $\zeta_q$ of the energy moments for $N = 9$, $\alpha = 0$, $p=2/3$, and various values of $\beta$. The black dotted line represents the self-similar behaviour $\zeta_q = 5q/3$, while the red dotted line display She-L\'ev\^eque scaling exponents~\cite{she1994universal}. (b)~Velocity flatness exponent $\zeta_2-2\zeta_1$ ($=-4\mu/9\approx-0.1$ for log-normal fits of turbulent statistics), together with the coefficient $-{\rm d}^2\zeta_p/{\rm d}p^2|_{p=0}$ often referred to as the \textit{intermittency coefficient}, obtained from a non-linear fit for  $q \in [0, 1]$. In inset: percentile local deviation between fit and data.}
\label{fig:beta_dependence}
\end{figure}
The role of the transfer fraction $\beta$ is illustrated in Figure~\ref{fig:beta_dependence}. As $\beta$ increases, the scaling exponents progressively depart from the self-similar prediction and develop an increasingly pronounced concavity. At the same time, all curves intersect at the exact point $(q,\zeta_q)=(3/2,5/2)$ imposed by the flux balance. These observations identify $\beta$ as the primary control parameter for intermittency. Physically, increasing $\beta$ enhances the strength of individual transfer events and therefore amplifies fluctuations of the energy flux across scales. In contrast, the limit $\beta\to0$ suppresses these fluctuations and recovers the self-similar K41 scaling $\zeta_q=5q/3$. Note that the scaling exponents obtained for $\alpha=0$, $\beta=1/5$, and $p=2/3$ are surprisingly close to those obtained from She-L\'ev\^eque multifractal model~\cite{she1994universal} adapted to include corrections from coarse graining, namely $\zeta_q^{\rm(SL)} =11q/9+2\,[1-(2/3)^{2q/3}]$.

\begin{figure}[htbp]
\centering
\begin{subfigure}[b]{0.48\textwidth}
\includegraphics[width=\textwidth]{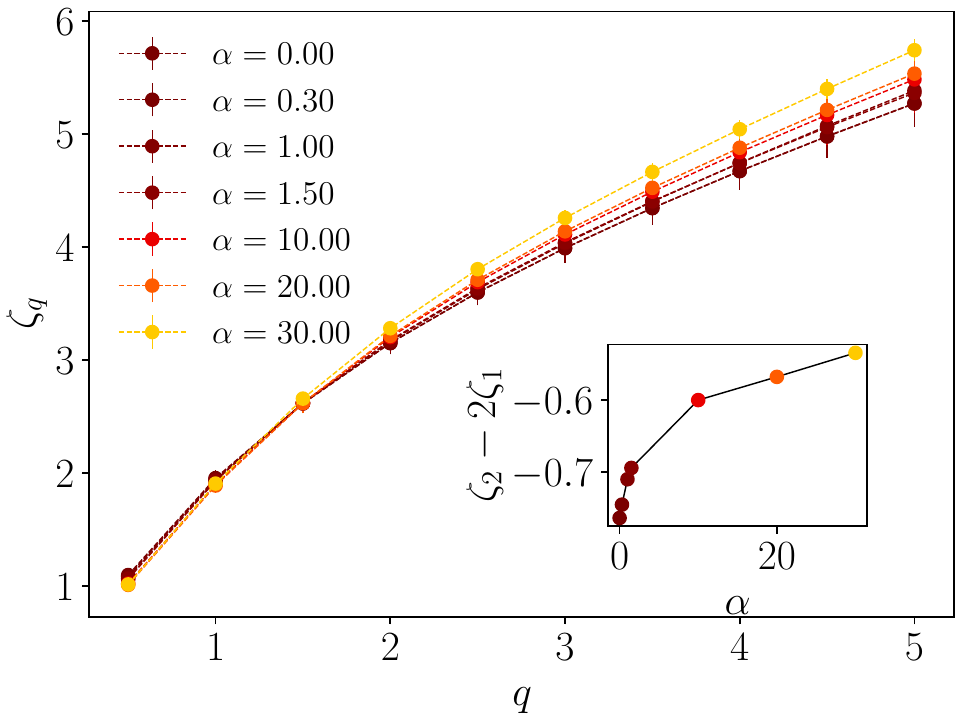}
\caption{$N=5$, $\beta=3/5$, $p=2/3$, various $\alpha$.\label{fig:alpha_dependence}}
\end{subfigure}
\hfill
\begin{subfigure}[b]{0.48\textwidth}
\includegraphics[width=\textwidth]{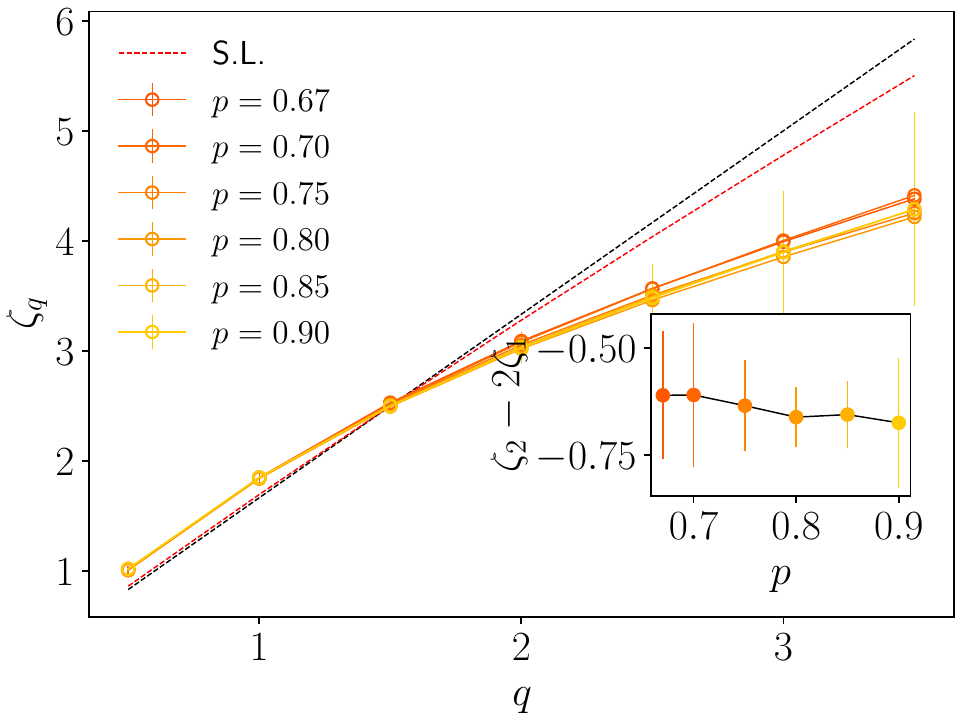}
\caption{$N=10$, $\alpha=0$, $\beta=3/5$, various $p$\label{fig:p_dependence}}
\end{subfigure}
\caption{Scaling exponents $\zeta_q$ of the energy moments for (a) various values of $\alpha$ with $p=2/3$ fixed and (b) various values of $p$ with $\alpha=0$.}
\label{fig:alpha_p_dependence}
\end{figure}
The influence of the flip rate $\alpha$ is illustrated in Figure~\ref{fig:alpha_dependence}. Increasing $\alpha$ systematically reduces the departure from self-similar scaling and therefore weakens intermittency. This behaviour is consistent with the interpretation of flips as spatial mixing events: by continuously redistributing energy among neighbouring branches of the tree, they tend to smooth out spatial inhomogeneities and reduce the strength of rare energetic bursts. Remarkably, however, intermittency does not disappear even in the strongly mixed regime. The scaling exponents remain visibly nonlinear functions of $q$ and do not recover the self-similar prediction $\zeta_q=5q/3$. This persistence reflects the fact that flips only exchange subtrees that share a common grandparent and therefore preserve part of the underlying hierarchical organisation of the cascade. As a consequence, a residual multiplicative structure survives at all values of $\alpha$, preventing complete restoration of self-similarity.

The dependence on the transfer probability $p$ is shown in Figure~\ref{fig:p_dependence}. The scaling exponents depend only weakly on this parameter, suggesting that intermittency is mainly affected by the mean direction of transfer only. This hypothesis may motivate the effectiveness of cascade models in describing these features of turbulence.

Taken together, these results identify the transfer fraction $\beta$ as the primary control parameter for intermittency, while $\alpha$ and $p$ modulate its intensity through their influence on spatial mixing and flux reversibility. In the following, we restrict ourselves to the values $\alpha = 0$ and $p= 2/3$. The latter has been fixed through comparison with 3D direct-numerical simulation data, in particular with the analysis of the statistics of the fluxes presented in \cite{yao2024forward}. The resulting nonlinear dependence of $\zeta_q$ on $q$ indicates that the energy distribution becomes increasingly broad at small scales and departs strongly from the self-similar K41 picture. To characterise these fluctuations more precisely, it is useful to move beyond scaling exponents and analyse the full statistical structure of the cascade. In the next subsection, we present evidence that the energy-transfer process naturally generates a log-divisible hierarchy and that its scaling properties can be described within a large-deviation framework. This provides a quantitative link between the microscopic transfer dynamics and the anomalous scaling exponents observed above.

\subsection{Log-divisibility and large deviations}
\label{subsec:logdiv}

The nonlinear dependence of the scaling exponents $\zeta_q$ on $q$ suggests that the logarithm of the energy, rather than the energy itself, is the natural variable in which to describe the cascade. This viewpoint is closely related to the classical multiplicative-cascade picture of intermittency, in which the energy at a given scale is obtained as the product of random transfer factors accumulated along a branch of the hierarchy.  Motivated by this analogy, we investigate whether the stationary state of the present model can be described by a log-divisible process, namely
\begin{equation}
	\log_2 E_{n,j} = n\log_2\lambda_- + X_{n,j},\qquad\text{with}\quad X_{n,j} \overset{\rm law}{\sim} \sum_{i=1}^{K_n} \log_2 w_i.
  \label{eq:logdiv_def}
\end{equation}
The $w_i$ are referred to as multipliers and at this stage, neither the number of factors $K_n$ nor their correlation properties are specified. The only constraint imposed by the exact stationary flux balance is $\langle 2^{3\,X_{n,j}/2} \rangle = 1$, which guarantees the exact scaling relation $M_{3/2}(n) = \lambda_-^n$.

\begin{figure}[t]
\centering
\begin{subfigure}[b]{0.48\textwidth}
\includegraphics[width=\textwidth]{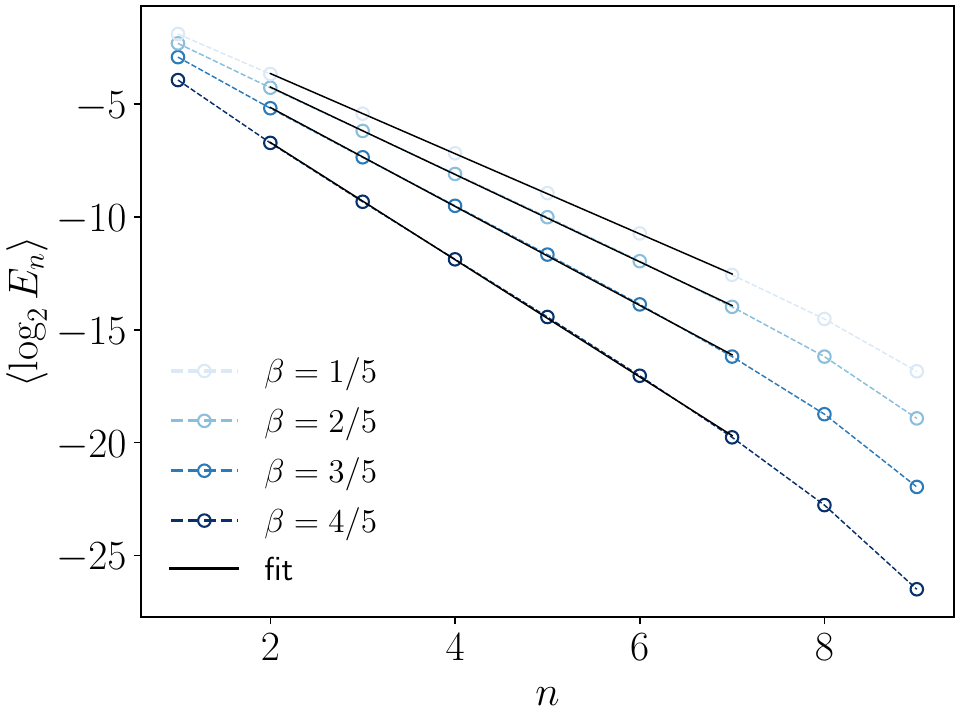}
\caption{\label{fig:mean_var_logE_beta0.2}}
\end{subfigure}
\hfill
\begin{subfigure}[b]{0.48\textwidth}
\includegraphics[width=\textwidth]{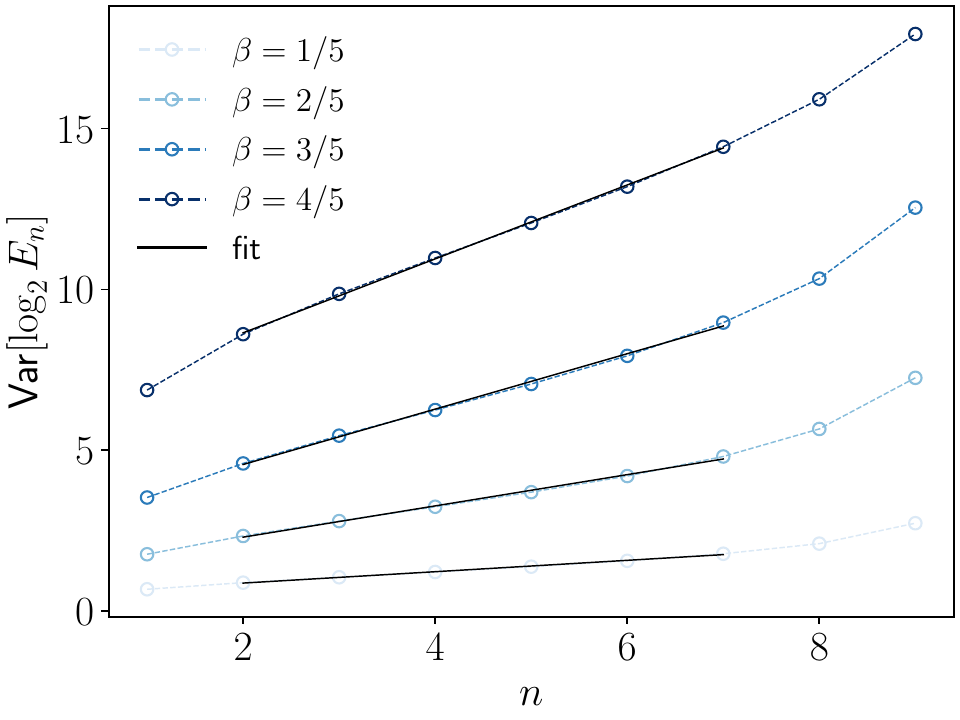}
\caption{\label{fig:mean_var_logE_beta0.6}}
\end{subfigure}
\caption{(a) Mean and (b) variance of $\log_2 E_{n,j}$ as functions of the scale level $n$ for different values of $\beta$, with $\alpha=0$ and $p=2/3$. The average logarithmic energy decreases approximately linearly with $n$, while its variance grows approximately linearly. Such
observation is consistent with a log-divisible description in which $\log E_{n,j}$ is the sum of many weakly dependent random contributions. 
Solid lines indicate inertial-range linear fits The expected scale dependence is derived by assuming Equations~\eqref{eq:logdiv_def} and is given by: $\langle \log_2 E_{n} \rangle = (n - n^\star) \langle \log w \rangle+ \log E^\star$ and $\mathsf{Var}[\log_2 E_{n}] = (n-n^\star) \mathsf{Var}[\log w] $, with $n = \log \ell$ and $n^\star = \log \ell^\star$ and $w$ multipliers assumed to be i.i.d. random variables defined as $\mathcal{M}^{(1)}$ from Equation~\ref{eq:multiplier}.   
Increasing $\beta$ significantly enhances the growth rate of the variance, reflecting the stronger intermittency observed in the scaling exponents.}
\label{fig:mean_var_logE}
\end{figure}

If the increments $\log w_i$ are weakly correlated, one expects $X_{n,j}$ to satisfy a central-limit theorem and, more generally, a large-deviation principle. A first consequence is that the mean and variance of $X_{n,j}$ should grow linearly with the number of summed multipliers $K_n$. Figure~\ref{fig:mean_var_logE} confirms this prediction for both $\beta=1/5$ and $\beta=3/5$, suggesting that $K_n \sim n$ in the inertial range. We find that the average value of $\log_2 E_{n,j}$ decreases linearly with $n$, and similarly variance grows approximately linearly over a broad range of scales. The growth rate of the variance increases markedly with $\beta$, reflecting the stronger intermittency observed in the previous subsection.
In order to formulate a large deviation principle, it is first necessary
to account for the boundary corrections that can be observed. So we introduce the local scaling exponent
\begin{equation}
	h= \frac{\log_2(E/E^\star)}{\log_2(\ell/\ell^\star)},
\label{eq:def_h}
\end{equation}
where $E^\star$ and $\ell^\star$ are reference scales obtained from the linear fits in Figure~\ref{fig:mean_var_logE} . The large-deviation hypothesis states that the probability density of $h$ behaves for large $n$ (small scale $\ell_n$) as
\begin{equation}
	p_n(h) \asymp 2^{-n\,I(h)} = \ell_n^{I(h)}  \quad\rightarrow\quad I(h) = \frac{\log p_n (h)}{\log ( \ell_n/\ell^\star)}
\label{eq:LDP}
\end{equation}
where $I(h)$ is a rate function independent of scale in the large $n$ limit. In multifractal terminology, $h$ plays the role of a fluctuating \textit{local scaling exponent} while $I(h)$ measures the \textit{codimension} of the set of points sharing the same value of $h$. Similarly to how we defined $h$ in Equation~\eqref{eq:def_h}, we account for boundary corrections to the large deviation function by computing $I(h)$ according to the leftmost definition in Equation~\eqref{eq:LDP}. In this approximation the moments of the energy are given by $\langle E^q \rangle \approx \int \ell_n^{qh +I(h)} dh$. Since we are interested in the limit $n \rightarrow \infty$ where the scale becomes infinitesimal, the scaling exponent is given by $\zeta_q = \inf_h \{ qh + I(h)\}$ that can be identified as the Legendre transform of $I(h)$.

\begin{figure}[htbp]
\centering
\begin{subfigure}[b]{0.48\textwidth}
\includegraphics[width=\textwidth]{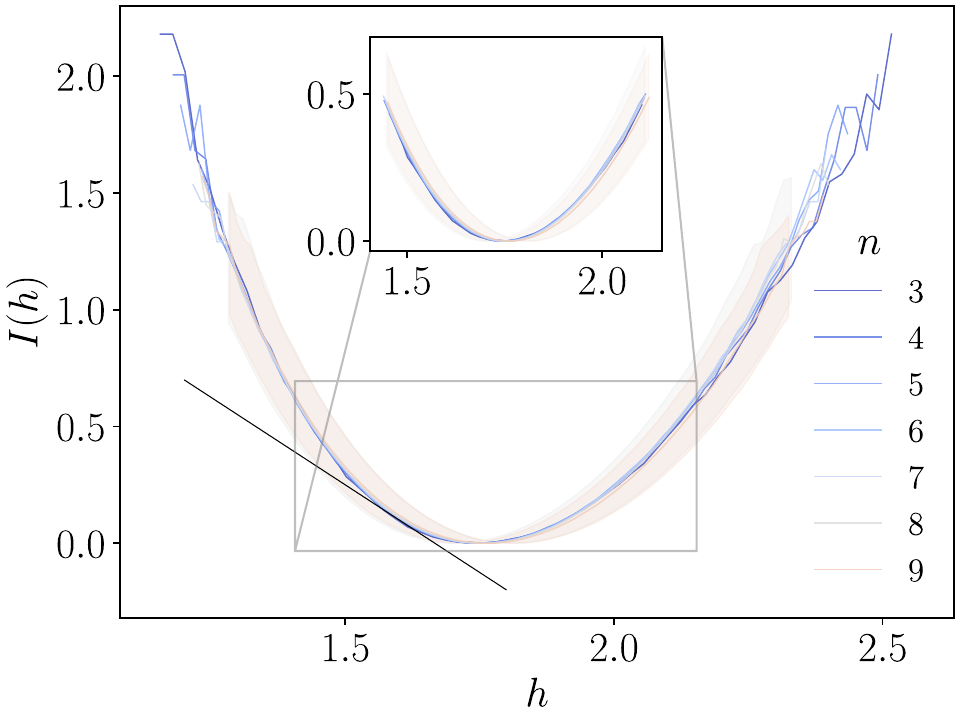}
\caption{$\beta=1/5$\label{fig:current__alpha0.00_beta0.20}}
\end{subfigure}
\hfill
\begin{subfigure}[b]{0.48\textwidth}
\includegraphics[width=\textwidth]{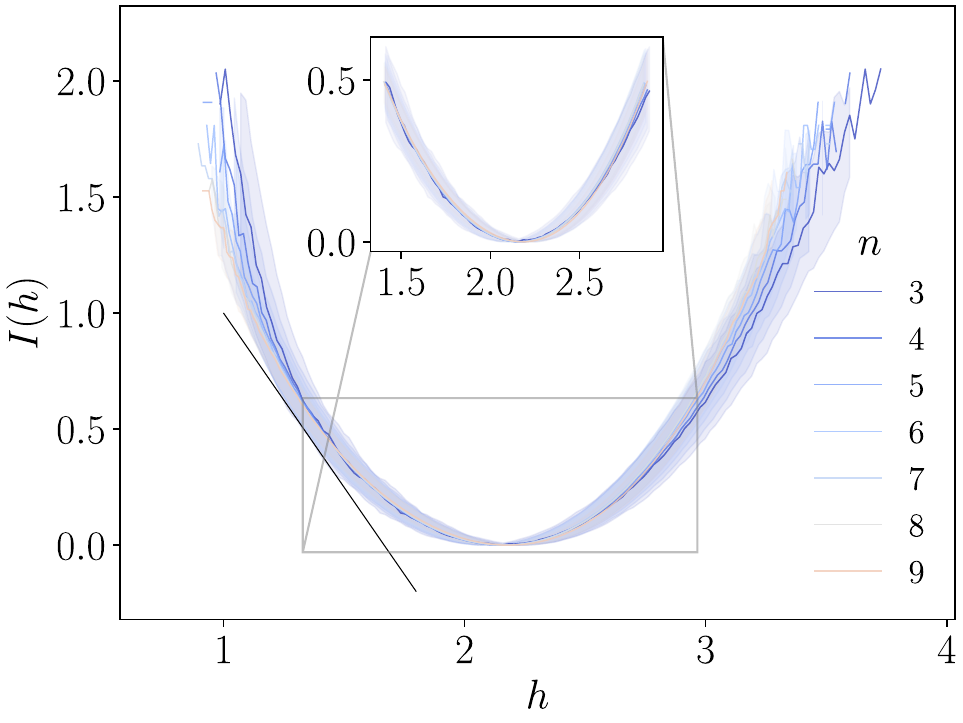}
\caption{$\beta=3/5$\label{fig:current__alpha0.00_beta0.60}}
\end{subfigure}
\caption{Large deviation currents $I(h)$ as defined in equation (\ref{eq:LDP}). The black line corresponds to the constraint originating from the $4/5$-law, imposing tangency of $I(h)$ to the line $3/2 h + 5/2$. Deviations are attributed to systematic errors due to the choice of the inertial range, possibly reduced by investigating larger systems.}
\label{fig:LD_current}
\end{figure}
Figure~\ref{fig:LD_current} tests this prediction for two representative values of the transfer fraction, $\beta=2/5$ and $\beta=3/5$. After the appropriate rescaling, the distributions obtained at different scale levels collapse onto a common rate function. The collapse improves as the system size increases and is particularly convincing near the minimum of $I(h)$, while deviations remain visible in the far tails. These departures are most likely finite-size effects associated with the proximity of the forcing and dissipative boundaries which introduce systematic errors in the evaluation of the large deviation function $I(h)$.

\begin{figure}[htbp]
\centering
\begin{subfigure}[b]{0.48\textwidth}
\includegraphics[width=\textwidth]{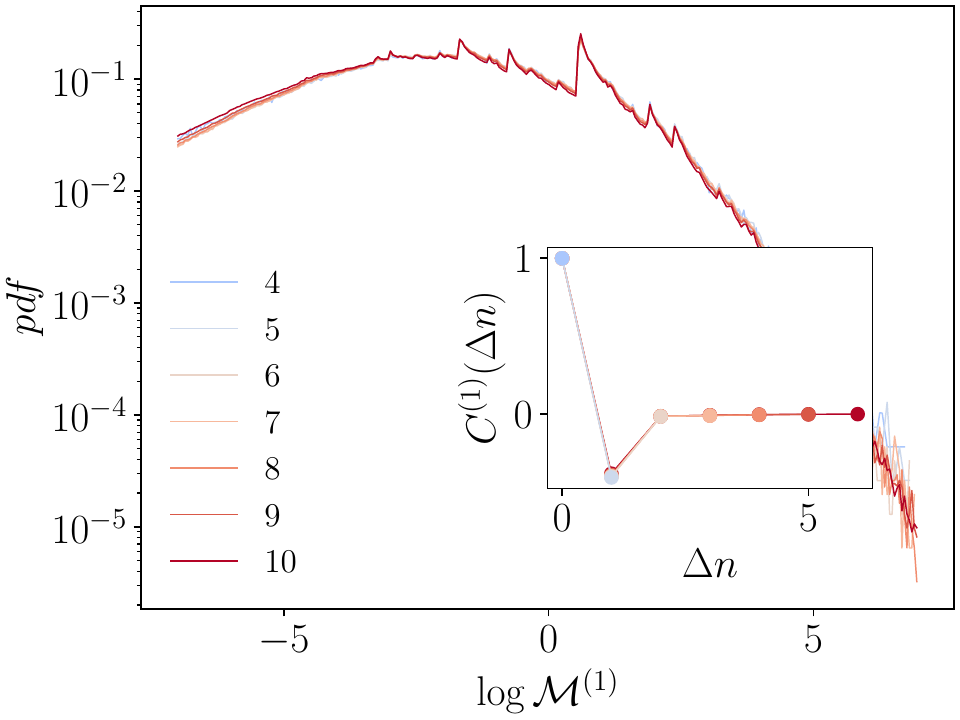}
\caption{$\beta=3/5$\label{fig:mean_var_multipliers}}
\end{subfigure}
\hfill
\begin{subfigure}[b]{0.48\textwidth}
\includegraphics[width=\textwidth]{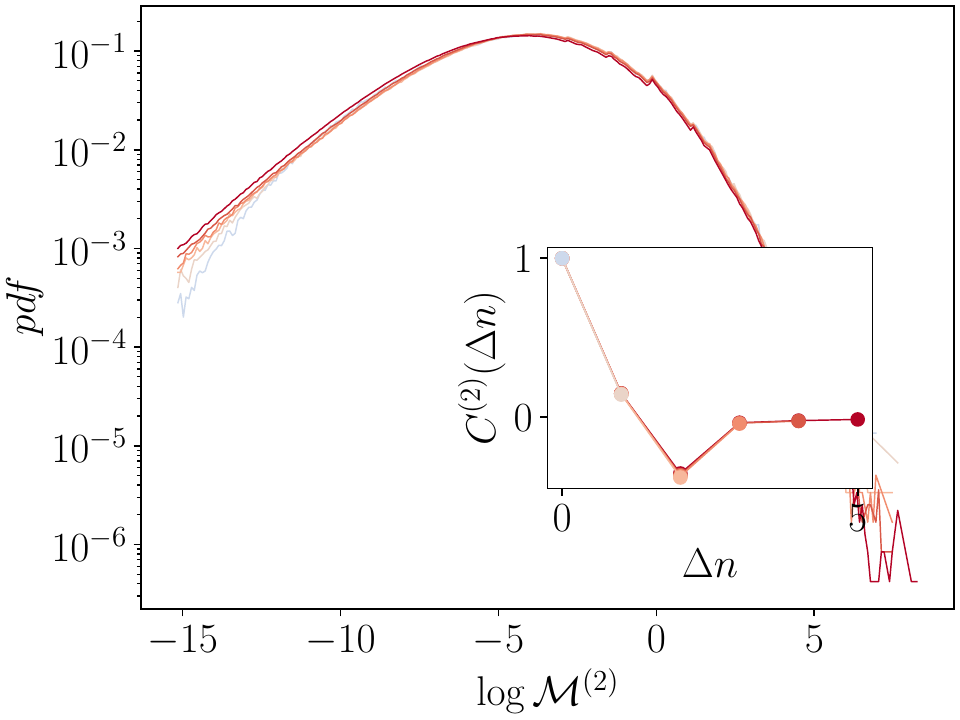}
\caption{\label{fig:pdf_multipliers}}
\end{subfigure}
\caption{ Steady-state distributions of the multipliers $\mathcal{M}^{(k)}_n$ evaluated at different levels $n$ (colors) and for $k= 1$ (a) and $k = 2$ (b). The distributions evaluated at different scales show a good overlap, supporting the validity of a log-divisible statistics. Weak deviations can mostly be appreciated at the boundaries of the inertial range. The inset of each figure shows the correlation of $\log \mathcal{M}^{(k)}$, defined by $C^{(k)}(n,m) = (\langle \log \mathcal{M}^{(k)}_n \log \mathcal{M}^{(k)}_m\rangle- \langle \log \mathcal{M}^{(k)}\rangle^2)/\mathsf{Var}[\log \mathcal{M}^{(k)}]$. In the definition we have, for simplicity, taken advantage of scale invariance of one point statistics of the multipliers. Scale invariance also implies that $C^{(k)}(n,m) = C^{(k)}(|n-m|)$. The inset shows the correlations $C^{k}(n, n - \Delta n)$ as a function of $\Delta n$ and for different values of $n$ (labeled by different colors). For large scale-separations the decay is exponential,
further supporting the existence of a large deviation principle for $\log E_n$. 
}
\label{fig:multipliers}
\end{figure}

The log-divisible picture can also be directly tested by evaluating the statistics of scale-to-scale multipliers. For a node $(n,j)$, we define the multiplier
\begin{equation}
	\mathcal{M}_{n,j}^{(k)} = \frac{E_{n,j}}{E_{n-k,P^k(j)}},
\label{eq:multiplier}
\end{equation}
where $P^k(j)$ denotes the ancestor of node $(n,j)$ located $k$ levels above in the tree. In a strictly multiplicative cascade, the statistics of such multipliers  are assumed independent of the scale level $n$.  In such a formulation it would also follow that $K_n \approx \lfloor n/k \rfloor $. 

Figure~\ref{fig:mean_var_multipliers} shows the mean one-step ($k=1$) and two-step ($k=2$) multipliers 
as functions of the scale level $n$ for $N=9$. Away from the forcing and dissipative boundaries, both 
means vary only weakly with $n$, suggesting approximately scale-invariant multiplier statistics. This 
observation is supported by Figure~\ref{fig:pdf_multipliers}, where the probability 
density functions of $\mathcal{M}^{(1)}_n$ collapse reasonably well across inertial-range scales. Although boundary effects 
remain visible near the largest and smallest scales, the approximate scale invariance of the multiplier 
distributions supports a multiplicative description of the cascade.  The observed scale-independence of the multiplier statistics is 
therefore consistent with the large-deviation collapse shown in Figure~\ref{fig:LD_current}. Though the 
connection between the two is not trivial~\cite{calascibetta2025hidden} due to non-zero correlations of the multipliers,
these results provide additional evidence for a log-divisible description of the stationary state. Taken together, the 
anomalous scaling of the moments, the linear growth of the mean and variance of $\log E_{n,j}$, the 
existence of a scale-independent rate function $I(h)$, and the approximate stationarity of multiplier 
statistics all point towards a common picture: intermittency arises from the accumulation of many weakly 
correlated multiplicative fluctuations along the cascade hierarchy.

\section{Spontaneous stochasticity in an inherently random system}
\label{sec:spont_stoch}

Spontaneous stochasticity describes a singular loss of predictability: perturbations of vanishing amplitude, confined to progressively smaller scales, can produce finite differences at a fixed observation scale after a finite time. In the present model, the analogue of the inviscid limit is the infinite-depth limit $N\to\infty$, in which the dissipative cut-off moves towards vanishing length scales while the inertial-range dynamics remain fixed. Following the idea of the \textit{real butterfly effect} proposed by Lorenz (see, e.g., \cite{palmer2014}), we ask whether a perturbation introduced at the finest resolved level becomes irrelevant at any fixed scale as $N$ increases, or instead generates a finite separation between initially coincident evolutions. This question requires care because the cascade dynamics are already stochastic at every finite $N$. Two replicas driven by independent realisations of the Markov jump process would separate even in the absence of an initial perturbation. Such decorrelation reflects the randomness explicitly prescribed by the model and does not, by itself, constitute spontaneous stochasticity. The phenomenon we seek is instead a non-vanishing response to an arbitrarily small ultraviolet perturbation, after suppressing this independent source of decorrelation. In this sense, the distinction is between the dynamical randomness of the jump process and an intrinsic loss of predictability associated with the infinite-depth limit.

\begin{figure}[htbp]
\centering
\begin{subfigure}[b]{0.32\textwidth}
\includegraphics[width=\textwidth]{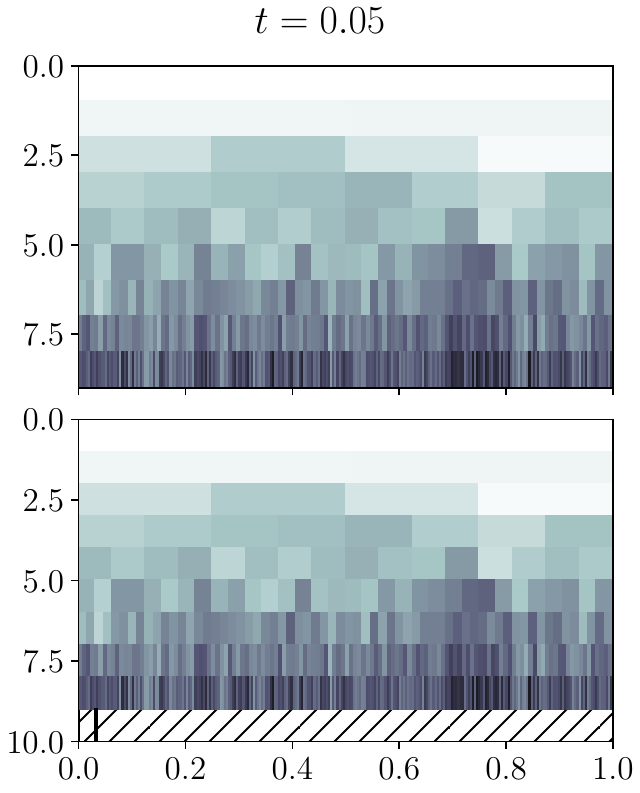}
\caption{}
\end{subfigure}
\hfill
\begin{subfigure}[b]{0.32\textwidth}
\includegraphics[width=\textwidth]{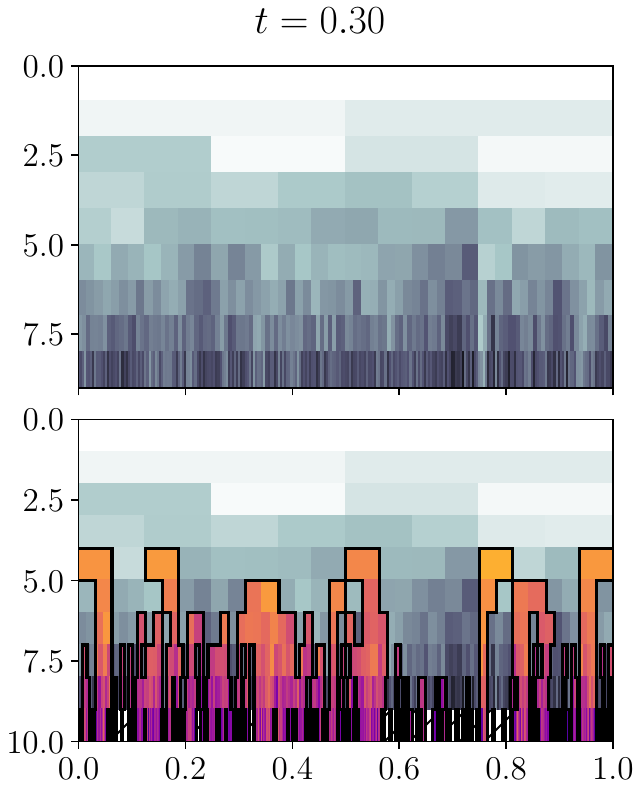}
\caption{}
\end{subfigure}
\begin{subfigure}[b]{0.32\textwidth}
\includegraphics[width=\textwidth]{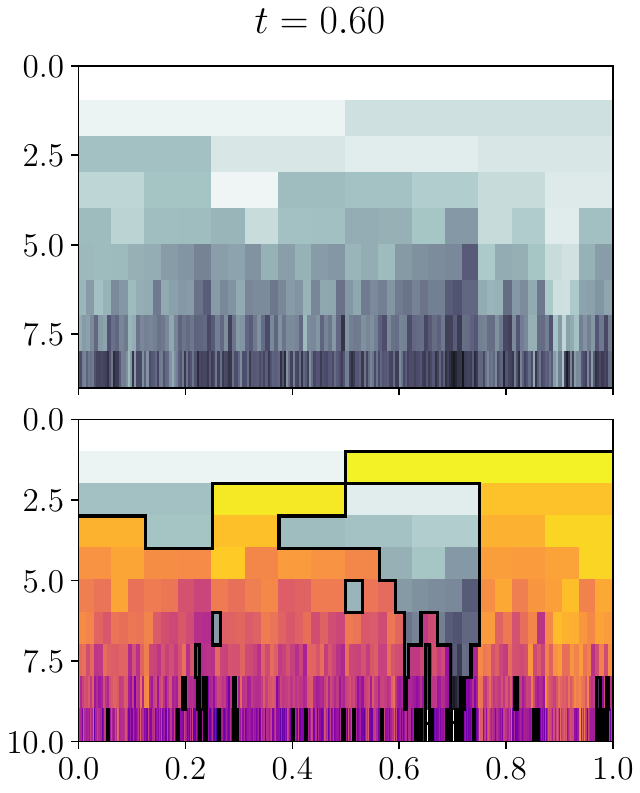}
\caption{}
\end{subfigure}
\caption{Protocol for studying spontaneous stochasticity (top row: reference system, bottom row: perturbed system): (a)~Injection of an initial perturbation at small scales. (b)~Propagation of the perturbation in the inertial range. (c)~The noise reaches the largest scale $n=1$. The images are taken from a simulation executed with $N \mapsto N+1 $ small-scale perturbation and $\beta = 0.6$, $p = 2/3$, $\alpha = 0$, $N = 10$.}
\label{fig:spontaneous_protocol}
\end{figure}
Our protocol illustrated in Figure~\ref{fig:spontaneous_protocol}, implements this distinction through a coupling of two replicas. We sample a configuration from the statistically stationary state and initialise two cascades identically, apart from a perturbation at the finest resolved level. We then track the set of sites causally affected by this perturbation.  Outside this set, the replicas use shared random driving and undergo identical updates, while at affected sites, they are allowed to evolve independently. Whenever a transfer from an affected site reaches an unaffected site, the latter is added to the affected set. Thus, independent dynamical randomness is released only where the initial perturbation has had a causal influence. In the absence of a perturbation, the replicas remain identical. This coupling allows us to test whether uncertainty introduced at the ultraviolet cut-off can reach a fixed inertial-range scale in a time that remains finite as $N\to\infty$. A non-vanishing separation in this limit, with the initial perturbation tending to zero, would provide evidence of spontaneous stochasticity under the chosen coupling, rather than merely reflecting the stochastic nature of the individual cascades.

To assess whether the resulting separation statistics depend on how small-scale uncertainty is introduced, we consider three perturbation protocols. The first consists of an instantaneous change of the energy at the smallest scale $n=N$. The second adds a small stochastic noise at the same scales delta correlated in time. The third is a change of microscopic regularisation: a cascade with $N$ levels is compared with the restriction to the first $N$ levels of a cascade with $N+1$ levels. This last protocol is particularly stringent, since no finite perturbation is imposed at any resolved scale; only the unresolved continuation of the cascade is modified. For each protocol, the experiment is repeated over independent stationary initial configurations and independent realisations of the coupled Markov dynamics; all reported statistics correspond to annealed averages over the dynamics and initial states. 
The separation between the two replicas is quantified by the scale-dependent moments
\begin{equation}
D_n^{(q)}(t) = \left\langle \sum_{j \in L_n} \left| E_{n,j}(t)^{q/2}-E^\prime_{n,j}(t)^{q/2} \right|^2 \right\rangle,
\end{equation}
where $E_{n,j}$ and $E^\prime_{n,j}$ denote the energies in the reference and perturbed systems, and the average is over stationary initial conditions and over the Markov dynamics. In particular, we will focus on the total \textit{linear} separation in energy is measured by $\Delta^{(1)}(t)=\sum_n D^{(1)}_n(t)$.

\begin{figure}[t]
\centering
\begin{subfigure}[b]{0.48\textwidth}
\includegraphics[width=\textwidth]{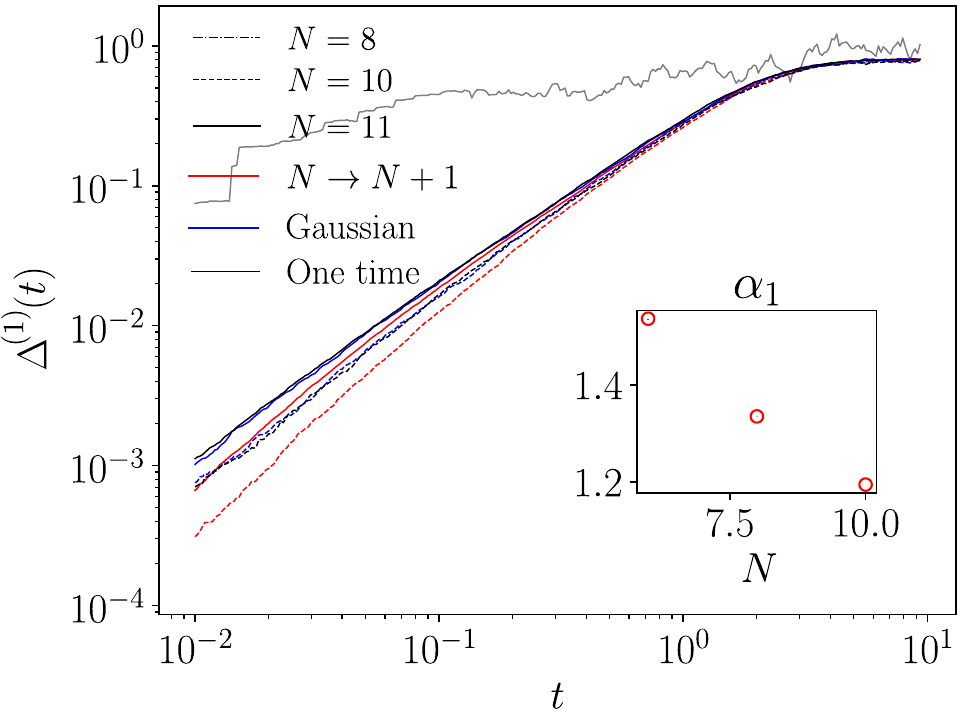}
\caption{\label{fig:time_separation}}
\end{subfigure}
\hfill
\begin{subfigure}[b]{0.48\textwidth}
\includegraphics[width=\textwidth]{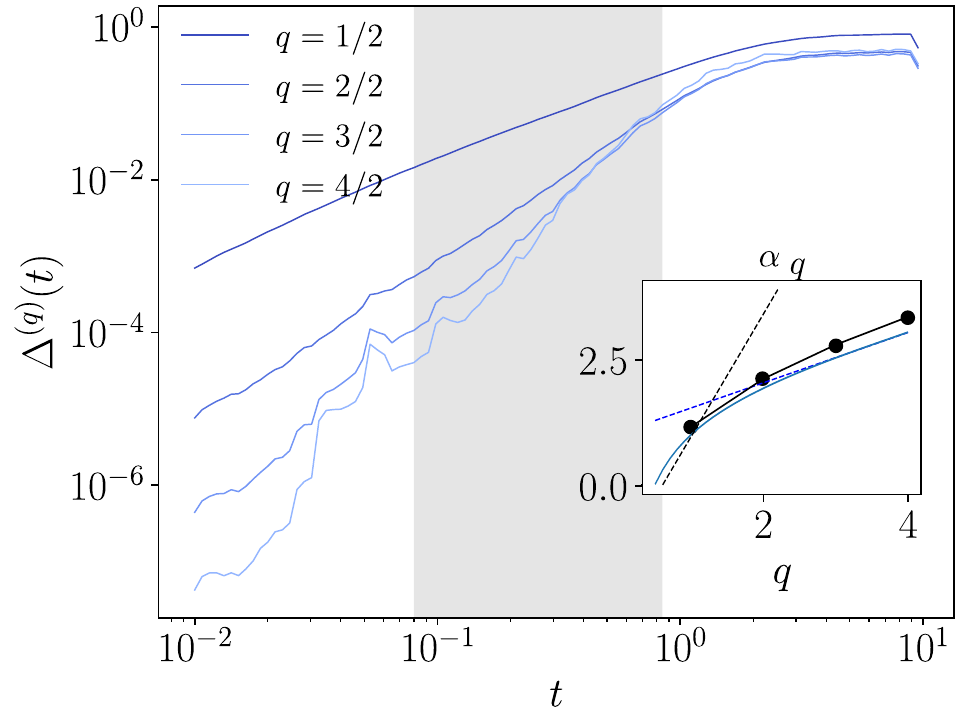}
\caption{\label{fig:anom_stoch}}
\end{subfigure}
\caption{Spontaneous stochasticity in the cascade model.
(a) Linear separation $\Delta^{(1)}(t)$ for different depths $N$ and different perturbation protocols. The collapse of the curves shows that the macroscopic response is insensitive to both the position of the small-scale cut-off and the precise form of the ultraviolet perturbation. The color of the line indicates the small-scale perturbation used, while the linestyle represents system size. The inset finally shows the estimated values of $\alpha_1$ for the perturbation scheme $N \rightarrow N+1$. The solid gray line represents the separation evaluated for two independent systems initialized to the same state. The growth in this case is much faster, occurring at times much smaller than those displayed where the separation between states has saturated to that of two decorrelated systems. 
(b) Higher order separations $\Delta^{(q)}(t)$, it is clear that there is a common trend between the various curves. The gray region corresponds to where we have done a power-law fit to obtain the temporal scalings of the separations. In the inset the resulting exponents (black dots) are compared with what found through a multifractal analysis (Equation~\eqref{eq:legendre_growth}). The black dotted line shows the K41 prediction, the blue dotted line the  scaling in Equation~\eqref{eq:boundary_growth} and the blue solid line the results of Equation~\eqref{eq:legendre_growth}. }
\label{fig:spontaneous_results}
\end{figure}
The results are shown in Figure~\ref{fig:spontaneous_results}. The most striking feature shown in Figure~\ref{fig:time_separation}, is that the total separation does not vanish as $N$ increases. Although the perturbation is injected at smaller and smaller scales, the linear separation $\Delta^{(1)}(t)$ reaches a finite value on an $O(1)$ time. Moreover, the curves obtained for different depths collapse after a short initial transient. This indicates that the time needed for the perturbation to reach the largest scale does not diverge in the limit $N\to\infty$. In this sense, the model displays spontaneous stochasticity: an arbitrarily remote small-scale perturbation produces a finite macroscopic difference after a finite time.
A second important observation is the robustness with respect to the perturbation mechanism. Instantaneous perturbations, persistent small-scale noise, and the change $N\mapsto N+1$ all lead to the same inertial-range growth of the total separation. The details of the ultraviolet perturbation are rapidly forgotten. What remains is a universal response of the cascade, controlled by the stationary intermittent dynamics rather than by the microscopic forcing of the perturbation. 
The same figure compares the temporal growth of the perturbations under the chosen protocol with the dynamical separation of two trajectories evolving independently. It is clear that the latter shows a much faster growth, having almost saturated to the steady-state value on timescales associated with the inertial-range dynamics. The introduction of the correlated dynamics is thus necessary to filter out large part of this randomness, highlighting the intrinsic stochasticity attributed to upscale propagation of the perturbation.

\begin{figure}[tbp]
\centering
\begin{subfigure}[b]{0.48\textwidth}
\includegraphics[width=\textwidth]{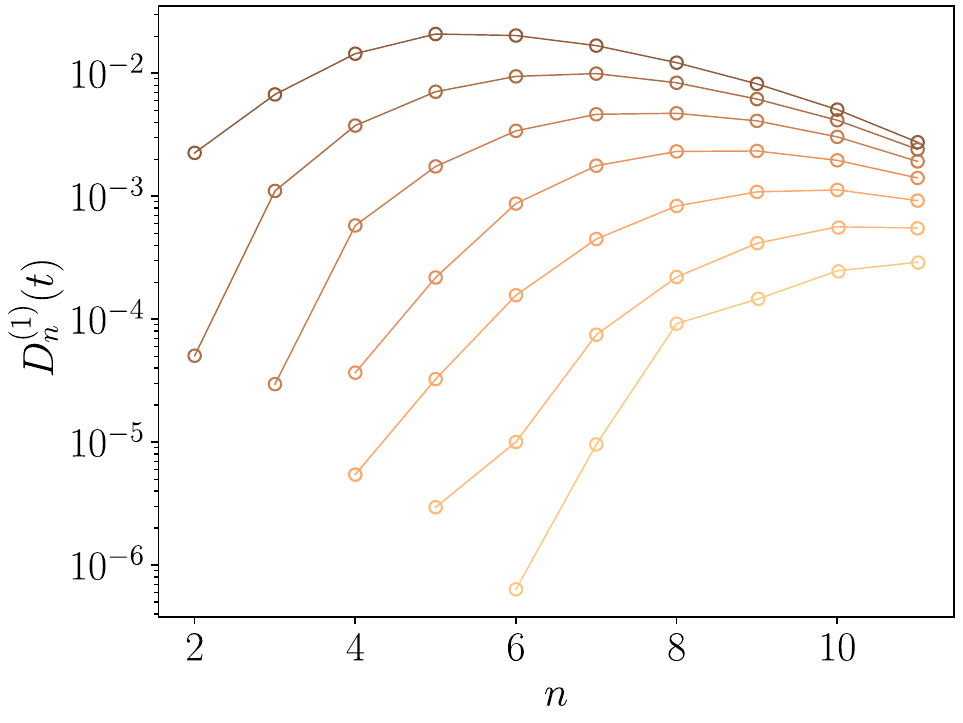}
\caption{\label{fig:upscale_propagate}}
\end{subfigure}
\hfill
\begin{subfigure}[b]{0.48\textwidth}
\includegraphics[width=\textwidth]{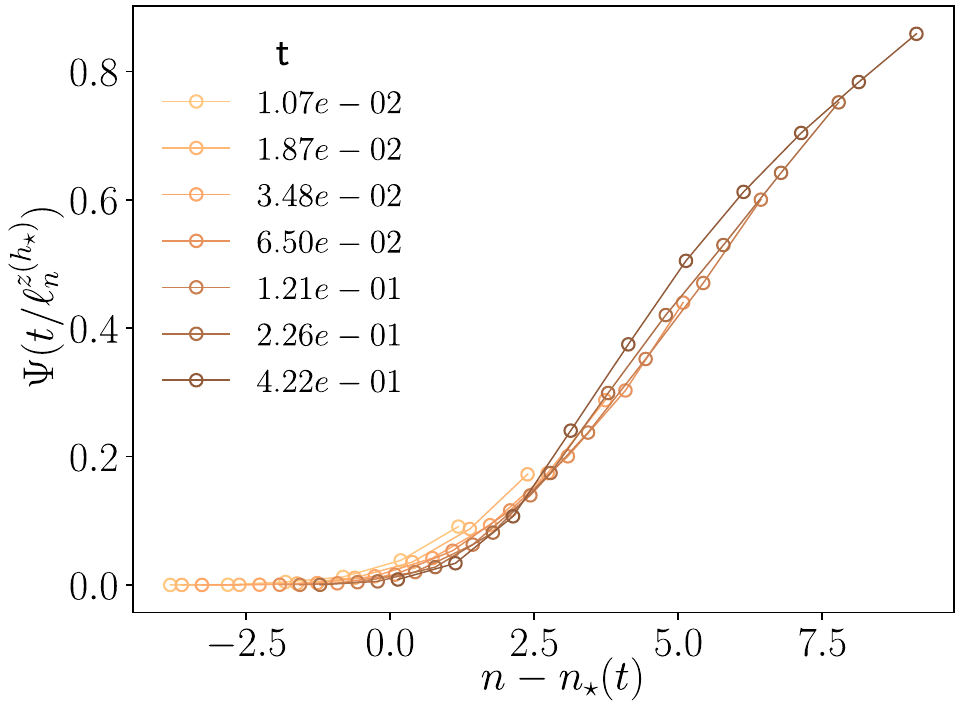}
\caption{\label{fig:time-wave}}
\end{subfigure}
\caption{Spontaneous stochasticity in the cascade model showing the scale-dependent separation $D^{(1)}_n(t)$ at successive times (in subfigure (a)). Subfigure (b) shows the evaluation of the function $\Psi$ of Equation~\eqref{eq:factorized_contribution} from the same dataset. Following the results on the intermittent corrections to $\alpha_q$, in such an evaluation we have assumed that $z(h)$ is given bu the K41 estimate, resulting in $n_\star (t) \sim - 3/2 \log_2 t$. All the simulations show results for the $N \rightarrow N+1$ perturbation with $p = 2/3, \alpha = 0$. }
\label{fig:spontaneous_wave}
\end{figure}

Figure~\ref{fig:upscale_propagate} gives a scale-resolved view of this upscale propagation process. At early times, the separation is localised near the smallest scales. It then propagates towards smaller values of $n$, that is, towards larger physical scales. The dynamics is therefore not a spatial spreading from one point to another, but an upscale propagation in scale space. Once the perturbation has reached the largest scale, the separation saturates and the scale-dependent profile becomes close to the stationary variance profile of the cascade. This suggests that the perturbation is no longer a small linear disturbance: the two replicas have become macroscopically decorrelated.

The propagation of a perturbation through the cascade can be formulated directly as a first-arrival problem on the dyadic tree. Let $T^{(N)}_{n,j}$ denote the first time at which the node $(n,j)$ is affected by a perturbation initially imposed at the finest level $N$. Since a parent node is affected as soon as one of its two children has transmitted the perturbation, the arrival times satisfy the min-plus recursion
\begin{equation}
	T^{(N)}_{n,j} = \min_{\sigma=0,1} \left[ T^{(N)}_{n+1,2j+\sigma} + \eta_{n+1,2j+\sigma}\right].
\label{eq:first_arrival_recursion}
\end{equation}
with $T^{(N)}_{N,k}=0$. Here $\eta_{n+1,2j+\sigma}$ is an exponential random variable with rate $\lambda^{({\rm u})}_{n+1,2j+\sigma} = (1-p)\, E_{n+1,2j+\sigma}^{1/2}/\ell_{n+1}^{3/2}$ corresponding to an upscale transmission from the child $(n+1,2j+\sigma)$ to the parent $(n,j)$. Iterating Equation~\eqref{eq:first_arrival_recursion} along all descendant paths gives
\begin{equation}
	T^{(N)}_{n,j} = \min_{k_N\in{\rm Desc}_N(n,j)} \sum_{m=n+1}^{N} \eta_{m,k_m},
\label{eq:first_arrival_path}
\end{equation}
where the minimum is taken over all descendants $k_N$ of $(n,j)$ at the perturbed level $N$. The $k_m$'s are such that $k_{m-1}=\lfloor k_m/2\rfloor$ and represent the path connecting $(N,k_N)$ to $(n,j)$. The affected set thus propagates upward through a coalescing first-passage process in scale space.

This formulation gives a direct criterion for finite-time propagation in the infinite-depth limit. Indeed, the minimum in Equation~\eqref{eq:first_arrival_path} is bounded from above by the time along any prescribed descendant path. Hence, after averaging over the energy field,
\begin{equation}
	\left\langle T^{(N)}_{n,j}\right\rangle \leq \frac{1}{1-p} \sum_{m=n+1}^{N} \ell_m^{3/2} \left\langle E_m^{-1/2}\right\rangle.
\label{eq:T_bound}
\end{equation}
If the negative moment scales as  $\langle E_m^{-1/2}\rangle \sim \ell_m^{\zeta_{-1/2}}$, the right-hand side of Equation~\eqref{eq:T_bound} remains bounded as $N\to\infty$ provided $\zeta_{-1/2}>-3/2$. In particular, the K41 estimate $E_m\sim \ell_m^{5/3}$ gives $\zeta_{-1/2}=-5/6$, reducing the bound to a convergent geometric sum $\sum_m \ell_m^{2/3}$. Numerical estimates of the negative-order moments, shown in Figure~\ref{fig:intermittency_fn_beta}, support this convergence criterion throughout the range of $\beta$ studied. The measured exponents lie below their K41 predictions, so that the previous estimate cannot establish convergence. Nevertheless, for all values of $\beta$ examined, we find $\zeta_{-1/2}>-3/2$. The upper bound in Equation~\eqref{eq:T_bound} is not sharp, because minimisation over exponentially many descendant paths can only reduce the arrival time, making the average sensitive to rare, fast branches.
Finite first-arrival times are not, by themselves, sufficient to determine the amplitude of the separation. One must also estimate the time needed for the two replicas to decorrelate once the perturbation has reached a node. The natural local time scale is the same as the transfer time, $\tau_{n,j}= \ell_n^{3/2}/E_{n,j}^{1/2}$. Thus, once $T_{n,j}\leq t$, the separation at $(n,j)$ is expected to relax toward its saturated value over a time of order $\tau_{n,j}$. This suggests the dynamical saturation estimate
\begin{equation}
	D_n^{(q)}(t) \simeq 2 \left\langle \sum_j E_{n,j}^{q} \Phi\!\left(\tfrac{t-T_{n,j}}{\tau_{n,j}}\right)\right\rangle ,
\label{eq:dynamical_saturation}
\end{equation}
where $\Phi(s)$ is a crossover function such that $\Phi(s)=0$ for $s<0$ and $\Phi(s)\to1$ for $s\gg1$. In the following, we use a sharp-arrival approximation in which the crossover function is replaced by the indicator that the node has already been reached, $\Phi \approx \boldsymbol{1}_{T_{n,j}\leq t}$. This amounts to assuming that the relaxation to the saturated separation is fast compared with the propagation time across neighbouring inertial-range levels. This leads to write $D_n^{(q)}(t) \simeq 2 \langle \sum_j E_{n,j}^{q} \boldsymbol{1}_{T_{n,j}\leq t} \rangle$. The total $q$-th order separation is then estimated as
\begin{equation}
	\Delta^{(q)}(t) = \sum_n D_n^{(q)}(t) \simeq 2 \sum_n \left\langle \sum_j E_{n,j}^{q} \boldsymbol{1}_{T_{n,j}\leq t} \right\rangle.
\label{eq:Delta_exit_time}
\end{equation}
The separation moments therefore probe the statistics of first arrivals with an energy weight $E_{n,j}^q$. Rare intense branches, which have both larger energy and shorter waiting times, might thus dominate the perturbation growth at large orders $q$.

The case $q=1$ is special because it can be related directly to the flux-balance moment. In the sharp-arrival approximation, a node $(n,j)$ becomes affected during the time interval $[t,t+{\rm d}t]$ if it has not yet been affected and if at least one of its two children transmits the perturbation upward during this interval. Hence, at the level of the first-passage approximation,
\begin{eqnarray}
	\frac{1}{2} \frac{{\rm d}}{{\rm d}t} D_n^{(1)}(t) &\simeq& \left\langle \sum_j E_{n,j} \left(1-\boldsymbol{1}_{T_{n,j}\leq t}\right) \sum_{\sigma=0,1} \lambda^{({\rm u})}_{n+1,2j+\sigma} \boldsymbol{1}_{T_{n+1,2j+\sigma}\leq t} \right\rangle \nonumber\\
	&\simeq& (1-p)\,\ell_{n+1}^{-3/2} \left\langle \sum_{j,\sigma} E_{n,j}\,E_{n+1,2j+\sigma}^{1/2} \left(1-\boldsymbol{1}_{T_{n,j}\leq t}\right)	 \boldsymbol{1}_{T_{n+1,2j+\sigma}\leq t} \right\rangle .
\label{eq:q1_front_current}
\end{eqnarray}
This expresses the growth of the first-order affected mass at level $n$ as an energy-weighted probability current through the front separating affected children from unaffected parents.

For arbitrary order $q$, K41 arguments would give $E_n\sim \ell_n^{5/3}$ with an associated transfer time scaling as $\tau_n \sim \ell_n^{2/3}$. When $q\geq3/5$, the sum over $n$ in the definition \eqref{eq:Delta_exit_time} of the total $q$-th order separation is dominated by the largest affected scale. This leads to estimate it as
\begin{equation}
	\Delta^{(q)}(t) \simeq 2 \sum_n \left\langle \sum_j E_{n,j}^{q} \boldsymbol{1}_{T_{n,j}\leq t} \right\rangle \sim \ell_{n_\star}^{5q/3-1},
\end{equation}
where $n_\star$ is the scale level such that $\tau_{n_\star}\sim t$, that is $\ell_{n_\star} \sim t^{3/2}$. This yields 
 \begin{equation}
	\Delta^{(q)}(t)\sim t^{\alpha_q}, \qquad \alpha_q^{\rm K41} = \frac{5q}{2}-\frac{3}{2}.
\end{equation}
For $q=1$, this gives $\alpha_1=1$, in agreement with dimensional estimates. However, for $q=2$, the K41 prediction $\alpha_2=7/2$ is significantly larger than the observed exponent, close to $\alpha_2\approx2.1$ as reported in Figure~\ref{fig:anom_stoch}. Since the growth is measured for $t<1$, a larger exponent corresponds to a slower onset. The dimensional K41 picture therefore predicts a growth that is too slow for the higher order separations.

This discrepancy is not merely a finite-size correction. It indicates that the growth of the $q$-th order separations $\Delta^{(q)}(t)$ is not governed by a typical K41 cascade time. These quantities are ensemble-averaged, energy-weighted quantities. They are therefore sensitive to the first arrival of the perturbation along atypically fast and energetic branches of the cascade. Intermittency must therefore enter at the level of the first-arrival statistics themselves. This can be achieved by supposing that along a local branch $E_{n,j}\sim \ell_n^h$, the associated transfer time will scale as $\tau_h(\ell)\sim \ell^{z(h)}$, with $z(h)=(3-h)/2$. If the set of branches with exponent $h$ has effective co-dimension $I(h)$, its contribution to the energy-weighted affected mass is estimated as
\begin{equation}
	\left\langle \sum_j E_{n,j}^{q}\,\boldsymbol{1}_{T_{n,j}\leq t} \right\rangle_h \sim \ell^{qh-1+I(h)} \boldsymbol{1}_{\ell^{z(h)}\lesssim t}.
\label{eq:h_contribution}
\end{equation}
For a given $h$, the largest affected scale at time $t$ satisfies $\ell_h(t)\sim t^{1/z(h)}$. The contribution of branches with exponent $h$ therefore scales as $t^{[qh-1+I(h)]/z(h)}$. Since the growth is measured for $t<1$, the dominant contribution is the one with the smallest exponent. This gives the phenomenological prediction
\begin{equation}
	\alpha_q = \inf_h \frac{qh-1+I(h)} {3/2-h/2}.
\label{eq:legendre_growth}
\end{equation}
This formula reduces to the K41 result when $I(h)=0$ at $h=5/3$ and $I(h)=+\infty$ otherwise. In the intermittent case, the minimum may be attained at smaller values of $h$, corresponding to more intense branches with shorter transfer times. This provides a natural mechanism for an exponent smaller than the K41 value at large orders $q$.

Equivalently, using the Legendre relation for the stationary exponents, Equation~\eqref{eq:legendre_growth} can be rewritten in a form involving only the stationary scaling exponents $\zeta_q$ of the energy. Indeed, if the minimum in Equation~\eqref{eq:legendre_growth} is reached at an interior value $h = h_\star$, the saddle point satisfies $3\alpha_q/2 +1 = (q+\alpha_q/2)h_\star+I(h_\star)$.  Setting the first derivative of the right-hand side of Equation~\eqref{eq:legendre_growth} to zero at $h = h_\star$ results in the second constraint $I'(h_\star) + (q + \alpha_q/2) = 0$ confirms that $h_\star$ also minimizes $(q+\alpha_q) h_\star + I(h)$. The last expression is recognized to be the Legendre transform that defines the scaling exponents $\zeta_q$, thus leading to the expression
\begin{equation}
	\zeta_{q+\alpha_q/2} = 1+\frac{3\alpha_q}{2},
\label{eq:rel_scalings}
\end{equation}
provided the minimiser lies in the interior of the admissible range of $h$. This form~\eqref{eq:rel_scalings} is useful because it involves only the measured exponents $\zeta_q$. It also makes clear that the growth exponent of the $q$-th order separation is controlled by stationary moments of order larger than $q$, not only by the saturated profile $M_q(n)$. For $q=1$, the value $\alpha_1=1$ obtained above turns Equation~\eqref{eq:rel_scalings} into $\zeta_{3/2}=5/2$, which is precisely the exact flux-balance result. 

If the minimum  in Equation~\eqref{eq:legendre_growth} is instead attained at the boundary $h=h_{\rm min}$ of the admissible spectrum, the interior relation~\eqref{eq:rel_scalings} must be replaced by the boundary selection
\begin{equation}
	\alpha_q = \frac{qh_{\rm min}-1+I(h_{\rm min})} {3/2-h_{\rm min}/2}.
\label{eq:boundary_growth}
\end{equation}
The results of Section~\ref{sec:intermittency} for $\beta = 3/5$ (see Figure~\ref{fig:alpha_dependence}) show an asymptotic behaviour of the measured exponents of the form $\zeta_q\simeq q h_{\rm min}+I(h_{\rm min})$, with $h_{\rm min}\approx0.6$ and $I(h_{\rm min})\approx2.26$. This suggests that for this value of the transfer fraction and for $q=2$, the minimum in Equation~\eqref{eq:legendre_growth} could be actually attained at the boundary. Equation~\eqref{eq:boundary_growth} then gives $\alpha_2 = [2h_{\rm min}-1+I(h_{\rm min})]/(3/2-h_{\rm min}/2) \approx 2.05$, in good agreement with the exponent observed in Figure~\ref{fig:time_separation}. The quadratic error growth is therefore governed not by a typical K41 cascade time, but by energy-weighted first arrivals along rare, intense, and rapidly transmitting branches of the intermittent cascade.

The approach presented above describes only the short-time behaviour of the separation energy and does not account for late-time features such as the saturation plateau. The truncation introduced in Equation~\ref{eq:h_contribution} retains only the contribution of the dominant fluctuation. Including subdominant fluctuations should smooth the sharp front: branches with smaller values of $h$ advance ahead of it, whereas those with larger values lag behind, broadening the transition towards saturation. This suggests the self-similar ansatz
\begin{equation}
	\left\langle \sum_j E_{n,j}^{q}\,\boldsymbol{1}_{T_{n,j}\leq t} \right\rangle_h \sim 2^n \langle E_{n}^q \rangle \Psi \left( \frac{t}{ \ell^{z(h)}_n }  \right),
\label{eq:factorized_contribution}
\end{equation}
which separates the asymptotic scaling of the energy moments from the self-similar time dependence. Using the K41 estimate for the front position, $n_\star \sim -\frac{3}{2}\log_2 t$, we extract the profile $\Psi$ in the corresponding rescaled coordinate. Figure~\ref{fig:time-wave} shows a good collapse of the profiles obtained at different times. However, the front spans approximately ten scale levels, making it difficult to resolve both the short-time growth regime and the saturation plateau within a single temporal snapshot. This broad transition suggests substantial finite-size effects, which may explain the deviations of the measured exponent $\alpha_1$ from its predicted value in figure~\ref{fig:time_separation}. Consistent with this interpretation, the inset of Figure~\ref{fig:time_separation} shows that increasing the system size brings the estimates of $\alpha_1$ closer to the theoretical prediction.

The observations of this section give a concrete interpretation of spontaneous stochasticity in the cascade model. The infinite-depth limit is not pathwise stable with respect to the microscopic boundary condition imposed at the end of the cascade. Equivalently, the unresolved small scales act as a non-trivial entrance boundary for the inertial-range dynamics. Although stationary finite-dimensional distributions may converge as $N\to\infty$, individual realisations need not converge under a natural synchronous coupling. The limiting dynamics should therefore be understood as a statistical evolution specified by an entrance law from arbitrarily small scales, rather than as a pathwise limit insensitive to the ultraviolet boundary.

This provides a useful analogy with high-Reynolds-number turbulence. In turbulent flows, perturbations introduced at dissipative scales, or changes in the small-scale regularisation, can be amplified through the inertial range and produce finite differences at large scales. The present model shows that this phenomenon does not require the full geometric complexity of the Navier--Stokes equations. It can already arise in a minimal stochastic cascade, provided that the small-scale dynamics become sufficiently fast and that intermittent fluctuations create rare, rapidly transmitting branches.

\section{Outlook and perspectives}
\label{sec:conclusion}

We have introduced a minimal dynamical model of the turbulent cascade based on a dyadic discretisation of the Kármán--Howarth--Monin--Hill equation. The model describes the evolution of coarse-grained energy variables through a continuous-time Markov jump process involving local inter-scale transfers and spatial mixing events. Despite its simplicity, it reproduces several fundamental features of turbulence within a common dynamical framework. The stationary state exhibits an exact analogue of Kolmogorov's $4/5$ law, higher order moments display anomalous scaling which is well described by a log-divisible process obeying a large-deviation principle. At the same time, perturbations introduced at the smallest scales propagate upscale and influence the largest scales in finite time, providing evidence for spontaneous stochasticity. The model therefore offers a simple setting in which anomalous dissipation, intermittency, and loss of predictability can be investigated simultaneously.

The present approach occupies an intermediate position between phenomenological multiplicative cascades and dynamical shell models. Like multiplicative cascades, it naturally generates multifractal statistics and log-divisible distributions. Like shell models, it incorporates an explicit dynamics, fluctuating transfer rates, and bidirectional energy exchanges. At the same time, its construction is directly rooted in the local energy balance embodied by the KHMH equation, providing a transparent connection with the underlying physics of turbulent energy transfers.
The simplicity of the model also makes it attractive from a broader statistical-mechanics perspective. It provides a minimal example of a driven dissipative system maintained far from equilibrium by energy injection at large scales and removal at small scales. As such, it offers a tractable framework for investigating questions related to large deviations, stochastic thermodynamics, fluctuation relations, and non-equilibrium steady states.

Several directions deserve further investigation. On the theoretical side, it would be valuable to establish more rigorously the existence and uniqueness of the stationary state, to characterise the correlations of multipliers, and to clarify the precise mechanisms underlying spontaneous stochasticity. The relation between intermittency and predictability, which appears naturally in the present framework, also deserves a more detailed analysis. On the modelling side, the formalism could be extended to incorporate additional conserved quantities, such as helicity or enstrophy, and to describe coupled cascades. The model could also be combined with Lagrangian particle dynamics in order to investigate turbulent transport and dispersion in intermittent environments and in particular the effect of the flip parameter $\alpha$.

While the present work focuses on direct cascades, the framework is sufficiently general to accommodate inverse-cascade configurations through an appropriate choice of boundary conditions. This opens the possibility of studying, within a unified setting, systems exhibiting upscale transfers of energy such as two-dimensional turbulence, rotating flows, geophysical turbulence, and wave turbulence. More broadly, we hope that the model introduced here will contribute to bridging the gap between phenomenological cascade descriptions and dynamical theories of turbulence. By providing a minimal framework in which anomalous dissipation, intermittency, and spontaneous stochasticity coexist and can be analysed quantitatively, it offers a promising route towards a statistical description of turbulent cascades and their universality classes.

\section*{Acknowledgements}

\bibliographystyle{rsta}

\dataccess{The data that support the findings of this study are
  available from the corresponding author on request.}

\aucontribute{This work has been initiated while the authors were attending the fall school \textit{Bridges over turbulent matters} held in October 2025 at the Institut d'\'Etudes Scientifiques de Carg\`ese in Corsica. All authors contributed equally to the design of the model, the implementation of the numerical method, the planning of the study, and the interpretation of the results. GFZ and JB took the leading role in the subsequent numerical and theoretical investigation of the model.
}

\competing{The authors declare that they have no competing interests.}

\funding{This work was supported by Agence Nationale de la Recherche (ANR) under grant \href{https://doi.org/10.67599/ANR-25-CE30-4603}{ANR-25-CE30-4603} and by the French government, through the Investments for the Future project UCA$^{\mathrm{JEDI}}$ ANR-15-IDEX-01 managed by the Agence Nationale de la Recherche. This work was also partially supported by the Regional  Programme MATH-AMSUD CH$A^2$MAN 2024 (grants BR:AMSUD3169225P and FR:AMSUD54247VM).}

\ack{We acknowledge \dots\ for discussions.}


\end{document}